%% file: letter_prl.tex
\documentclass[%
 reprint,
 amsmath,amssymb,
 aps,
 nofootinbib,
 superscriptaddress,
 preprintnumbers
]{revtex4-2}

\usepackage{amsmath,amssymb,amsthm}
\usepackage{stmaryrd}
\usepackage[dvipsnames]{xcolor}
\definecolor{regColor}{RGB}{190,40,120}
\usepackage{graphicx,booktabs,xstring}
\usepackage[export]{adjustbox}
\usepackage{tikz}
\usepackage{eso-pic}
\usetikzlibrary{arrows.meta,calc,positioning}
\usepackage[colorlinks=true,linkcolor=RoyalBlue,citecolor=RoyalBlue,urlcolor=RoyalBlue]{hyperref}
\usepackage{fontawesome5}%
\usepackage{orcidlink}
\usepackage{caption}
\usepackage{orcidlink}

\DeclareCaptionJustification{flush}{\raggedright}
\input{macros}
\colorlet{tubeColor}{gray!80}
\newcommand{\Fm}{\mathfrak F}
\newcommand{\Qm}{\mathfrak{Q}}
\makeatletter
\newcommand{\leqdot}{\mathrel{\mathpalette\leqdot@\relax}}
\newcommand{\leqdot@}[2]{\ooalign{$\m@th#1\leqslant$\cr\hidewidth\raise.22ex\hbox{$\m@th#1\mkern4mu\cdot$}\hidewidth\cr}}
\makeatother

\newcommand{\extgraph}[3][.5]{\adjustbox{valign=c}{\begin{tikzpicture}[scale=#1]
  \foreach \v/\x/\y in {#2}{\coordinate (v\v) at (\x,\y);}
  \foreach \a/\b/\st/\bend in {#3}{\decedge{\st}{v\a}{v\b}{bend left=\bend}{0}}
  \foreach \v/\x/\y in {#2}{\IfStrEq{\v}{0}{\filldraw[fill=white,draw=black,thick] (v\v) circle (2.6pt);}{\fill[black] (v\v) circle (2.5pt);}}
\end{tikzpicture}}}
\newcommand{\exttwo}[4][.5]{\extgraph[#1]{1/0/0,2/1.1/0,0/.55/.8}{1/2/#2/0,1/0/#3/0,2/0/#4/0}}
\newcommand{\symbolurl}{https://frwcoaction.ca/symbol}
\newcommand{\repolink}{\href{https://github.com/SpiralForm/frw-coaction}{\faGithub}}
\newcommand{\webappAlt}{\href{\symbolurl}{\adjustbox{valign=c}{\includegraphics[scale=1.5]{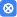}}}}
\newcommand{\exttwoE}[4][]{\adjustbox{valign=c}{\begin{tikzpicture}[scale=.44,
    pinched/.style={line width=.5pt,double,double distance=.9pt},
    broken/.style={line width=.6pt,dash pattern=on 1.2pt off .9pt},
    oriented/.style={line width=.6pt,decoration={markings,mark=at position .7 with {\arrow{Stealth[length=4.2pt,width=3.7pt]}}},postaction={decorate}},
    antioriented/.style={line width=.6pt,decoration={markings,mark=at position .3 with {\arrowreversed{Stealth[length=4.2pt,width=3.7pt]}}},postaction={decorate}}]
  \coordinate (v1) at (0,0); \coordinate (v2) at (1.1,0); \coordinate (v0) at (.55,.8);
  \IfStrEq{#1}{12}{\decedge{#2}{v1}{v2}{bend left=0}{1}}{\decedge{#2}{v1}{v2}{bend left=0}{0}}
  \decedge{#3}{v1}{v0}{bend left=0}{0}\decedge{#4}{v2}{v0}{bend left=0}{0}
  \filldraw[fill=white,draw=black,line width=.6pt] (v0) circle (3pt);%
  \foreach \v in {1,2}{\IfSubStr{#1}{\v}{\fill[regColor] (v\v) circle (4pt);}{\fill[black] (v\v) circle (3pt);}}
\end{tikzpicture}}}
\newcommand{\exttwoH}[4][]{\adjustbox{valign=c}{\begin{tikzpicture}[scale=.44,eqminor]
  \coordinate (v1) at (0,0); \coordinate (v2) at (1.1,0); \coordinate (v0) at (.55,.8);
  \eqminoredge{headColor}{#1}{#2}{1}{2}
  \decedge{#3}{v1}{v0}{bend left=0}{0}\decedge{#4}{v2}{v0}{bend left=0}{0}
  \filldraw[fill=white,draw=black,line width=.6pt] (v0) circle (3pt);
  \foreach \v in {1,2}{\IfSubStr{#1}{\v}{\fill[headColor] (v\v) circle (4pt);}{\fill[black] (v\v) circle (3pt);}}
\end{tikzpicture}}}
\tikzset{eqminor/.style={
    pinched/.style={line width=.5pt,double,double distance=.9pt},
    broken/.style={line width=.6pt,dash pattern=on 1.2pt off .9pt},
    oriented/.style={line width=.6pt,decoration={markings,mark=at position .7 with {\arrow{Stealth[length=4.2pt,width=3.7pt]}}},postaction={decorate}},
    antioriented/.style={line width=.6pt,decoration={markings,mark=at position .3 with {\arrowreversed{Stealth[length=4.2pt,width=3.7pt]}}},postaction={decorate}}}}
\newcommand{\eqminoredge}[5]{%
  \def\eqminorin{0}\IfSubStr{#2}{#4}{\IfSubStr{#2}{#5}{\def\eqminorin{1}}{}}{}%
  \IfStrEq{#3}{p}{\IfStrEq{\eqminorin}{1}{\draw[pinched,draw=#1] (v#4) -- (v#5);}{\draw[pinched] (v#4) -- (v#5);}}{\decedge{#3}{v#4}{v#5}{bend left=0}{0}}}
\newcommand{\extthreeEc}[7]{\adjustbox{valign=c}{\begin{tikzpicture}[scale=.44,eqminor]
  \coordinate (v1) at (0,0); \coordinate (v2) at (.85,0); \coordinate (v3) at (1.7,0); \coordinate (v0) at (.85,.8);%
  \eqminoredge{#1}{#2}{#3}{1}{2}\eqminoredge{#1}{#2}{#4}{2}{3}
  \decedge{#5}{v1}{v0}{bend left=0}{0}\decedge{#6}{v2}{v0}{bend left=0}{0}\decedge{#7}{v3}{v0}{bend left=0}{0}
  \filldraw[fill=white,draw=black,line width=.6pt] (v0) circle (3pt);
  \foreach \v in {1,2,3}{\IfSubStr{#2}{\v}{\fill[#1] (v\v) circle (4pt);}{\fill[black] (v\v) circle (3pt);}}
\end{tikzpicture}}}
\newcommand{\extthreeE}[6][]{\extthreeEc{regColor}{#1}{#2}{#3}{#4}{#5}{#6}}
\newcommand{\extthreeH}[6][]{\extthreeEc{headColor}{#1}{#2}{#3}{#4}{#5}{#6}}
\newcommand{\exttriEc}[8]{\adjustbox{valign=c}{\begin{tikzpicture}[scale=.44,eqminor]
  \coordinate (v1) at (0,0); \coordinate (v2) at (1.5,0); \coordinate (v3) at (.75,1.3); \coordinate (v0) at (.75,.43);
  \eqminoredge{#1}{#2}{#3}{1}{2}\eqminoredge{#1}{#2}{#4}{2}{3}\eqminoredge{#1}{#2}{#5}{1}{3}
  \decedge{#6}{v1}{v0}{bend left=0}{0}\decedge{#7}{v2}{v0}{bend left=0}{0}\decedge{#8}{v3}{v0}{bend left=0}{0}
  \filldraw[fill=white,draw=black,line width=.6pt] (v0) circle (3pt);
  \foreach \v in {1,2,3}{\IfSubStr{#2}{\v}{\fill[#1] (v\v) circle (4pt);}{\fill[black] (v\v) circle (3pt);}}
\end{tikzpicture}}}
\newcommand{\exttriE}[7][]{\exttriEc{regColor}{#1}{#2}{#3}{#4}{#5}{#6}{#7}}
\newcommand{\exttriH}[7][]{\exttriEc{headColor}{#1}{#2}{#3}{#4}{#5}{#6}{#7}}
\newcommand{\extgraphC}[3][.5]{\adjustbox{valign=c}{\begin{tikzpicture}[scale=#1]
  \foreach \v/\x/\y/\c in {#2}{\coordinate (v\v) at (\x,\y);}
  \foreach \a/\b/\st/\c in {#3}{\IfStrEq{\st}{p}{\draw[pinched,draw=\c] (v\a) -- (v\b);}{\decedge{\st}{v\a}{v\b}{bend left=0}{0}}}
  \foreach \v/\x/\y/\c in {#2}{\IfStrEq{\v}{0}{\IfStrEq{\c}{black}{\filldraw[fill=white,draw=black,thick] (v\v) circle (2.6pt);}{\filldraw[fill=\c!25,draw=\c,thick] (v\v) circle (3.4pt);}}{\IfStrEq{\c}{black}{\fill[black] (v\v) circle (2.5pt);}{\fill[\c] (v\v) circle (3.6pt);}}}
\end{tikzpicture}}}
\newcommand{\extgraphCB}[4][.5]{\adjustbox{valign=c}{\begin{tikzpicture}[scale=#1]
  \foreach \v/\x/\y/\c in {#3}{\coordinate (v\v) at (\x,\y);}
  #2%
  \foreach \a/\b/\st/\c in {#4}{\IfStrEq{\st}{p}{\draw[pinched,draw=\c] (v\a) -- (v\b);}{\decedge{\st}{v\a}{v\b}{bend left=0}{0}}}
  \foreach \v/\x/\y/\c in {#3}{\IfStrEq{\v}{0}{\IfStrEq{\c}{black}{\filldraw[fill=white,draw=black,thick] (v\v) circle (2.6pt);}{\filldraw[fill=\c!25,draw=\c,thick] (v\v) circle (3.4pt);}}{\IfStrEq{\c}{black}{\fill[black] (v\v) circle (2.5pt);}{\fill[\c] (v\v) circle (3.6pt);}}}
\end{tikzpicture}}}
\definecolor{splitColor}{RGB}{75,70,170}%
\colorlet{tailColor}{regColor}%
\definecolor{headColor}{RGB}{0,140,125}%
\newcommand{\exttwoCedge}[5]{%
  \IfStrEq{#1}{p}{\IfStrEq{#4}{#5}{\draw[pinched,draw=#4] (#2) -- (#3);}{\draw[pinched] (#2) -- (#3);}}{\decedge{#1}{#2}{#3}{bend left=0}{0}}}
\newcommand{\exttwoC}[7][.55]{\adjustbox{valign=c}{\begin{tikzpicture}[scale=#1]
  \coordinate (v1) at (0,0); \coordinate (v2) at (1.1,0); \coordinate (v0) at (.55,.8);
  \exttwoCedge{#2}{v1}{v2}{#5}{#6}\exttwoCedge{#3}{v1}{v0}{#5}{#7}\exttwoCedge{#4}{v2}{v0}{#6}{#7}
  \IfStrEq{#7}{black}{\filldraw[fill=white,draw=black,thick] (v0) circle (2.6pt);}{\filldraw[fill=#7!25,draw=#7,thick] (v0) circle (3.4pt);}
  \IfStrEq{#5}{black}{\fill[black] (v1) circle (2.5pt);}{\fill[#5] (v1) circle (3.6pt);}
  \IfStrEq{#6}{black}{\fill[black] (v2) circle (2.5pt);}{\fill[#6] (v2) circle (3.6pt);}
\end{tikzpicture}}}
\tikzset{figminor/.style={
    pinched/.style={line width=1.1pt,double,double distance=2.2pt},
    broken/.style={line width=1.1pt,dash pattern=on 2.4pt off 1.8pt},
    oriented/.style={line width=1.1pt,decoration={markings,mark=at position .64 with {\arrow{Stealth[length=5.5pt,width=4.6pt]}}},postaction={decorate}},
    antioriented/.style={line width=1.1pt,decoration={markings,mark=at position .36 with {\arrowreversed{Stealth[length=5.5pt,width=4.6pt]}}},postaction={decorate}}}}
\newcommand{\figvertex}{3.1pt}
\newcommand{\figextgraph}[3][.5]{\adjustbox{valign=c}{\begin{tikzpicture}[scale=#1,figminor]
  \foreach \v/\x/\y in {#2}{\coordinate (v\v) at (\x,\y);}
  \foreach \a/\b/\st/\bend in {#3}{\decedge{\st}{v\a}{v\b}{bend left=\bend}{0}}
  \foreach \v/\x/\y in {#2}{\IfStrEq{\v}{0}{\filldraw[fill=white,draw=black,line width=1.1pt] (v\v) circle (\figvertex);}{\fill[black] (v\v) circle (\figvertex);}}
\end{tikzpicture}}}
\newcommand{\figexttwotubed}[4][.5]{\adjustbox{valign=c}{\begin{tikzpicture}[scale=#1,figminor]
  \coordinate (v1) at (0,0); \coordinate (v2) at (1.1,0); \coordinate (v0) at (.55,.8);
  \pgfmathsetlengthmacro{\tr}{.38*#1*1cm}%
  \IfStrEq{#3}{p}{}{\IfStrEq{#4}{p}{}{\IfStrEq{#2}{b}{}{%
    \draw[tubeColor,line width=.8pt,rounded corners=\tr] ($(v1)+(-.4,-.4)$) rectangle ($(v2)+(.4,.4)$);}}}
  \IfStrEq{#3}{p}{}{\IfStrEq{#2}{p}{}{\IfStrEq{#2}{l}{}{\draw[tubeColor,line width=.8pt] (v1) circle[radius=.27];}}}
  \IfStrEq{#4}{p}{}{\IfStrEq{#2}{p}{}{\IfStrEq{#2}{r}{}{\draw[tubeColor,line width=.8pt] (v2) circle[radius=.27];}}}
  \decedge{#2}{v1}{v2}{bend left=0}{0}\decedge{#3}{v1}{v0}{bend left=0}{0}\decedge{#4}{v2}{v0}{bend left=0}{0}
  \filldraw[fill=white,draw=black,line width=1.1pt] (v0) circle (\figvertex);
  \fill[black] (v1) circle (\figvertex); \fill[black] (v2) circle (\figvertex);
\end{tikzpicture}}}
\newcommand{\tubedot}{2.5pt}
\colorlet{tubev1}{black}\colorlet{tubev2}{black}\colorlet{tubev3}{black}\colorlet{tubev4}{black}\colorlet{tubev5}{black}\colorlet{tubev6}{black}
\newcommand{\tubeminor}[4][.5]{\adjustbox{valign=c}{\begin{tikzpicture}[scale=#1]
  \foreach \v/\x/\y in {#2}{\coordinate (v\v) at (\x,\y);}
  \foreach \k/\tpath/\tsty in {#4}{%
    \pgfmathsetmacro{\pad}{.26+.13*(\k-1)}%
    \pgfmathsetlengthmacro{\tw}{2*\pad*#1*1cm}%
    \IfStrEq{\tsty}{dashed}{%
      \StrBetween[1,1]{\tpath}{(}{)}[\ha]\StrBetween[2,2]{\tpath}{(}{)}[\hb]\StrBetween[3,3]{\tpath}{(}{)}[\hc]%
      \draw[tubeColor,semithick,dash pattern=on 2.4pt off 1.8pt] let \p1=($(\hb)-(\ha)$), \p2=($(\hc)-(\hb)$), \p3=($(\ha)-(\hc)$),
        \n1={atan2(\y1,\x1)}, \n2={atan2(\y2,\x2)}, \n3={atan2(\y3,\x3)},
        \n4={Mod(\n1-\n3,360)}, \n5={Mod(\n2-\n1,360)}, \n6={Mod(\n3-\n2,360)} in
        ($(\ha)+(\n3-90:\pad)$) arc[start angle=\n3-90,delta angle=\n4,radius=\pad]
        -- ($(\hb)+(\n1-90:\pad)$) arc[start angle=\n1-90,delta angle=\n5,radius=\pad]
        -- ($(\hc)+(\n2-90:\pad)$) arc[start angle=\n2-90,delta angle=\n6,radius=\pad] -- cycle;}{%
    \IfSubStr{\tpath}{--}{%
      \IfSubStr{\tpath}{cycle}{%
        \filldraw[tubeColor,line width=\dimexpr\tw+.6pt\relax,line join=round] \tpath;
        \filldraw[white,line width=\dimexpr\tw-.6pt\relax,line join=round] \tpath;}{%
        \draw[tubeColor,line width=\dimexpr\tw+.6pt\relax,line cap=round,line join=round] \tpath;
        \draw[white,line width=\dimexpr\tw-.6pt\relax,line cap=round,line join=round] \tpath;}}{%
      \filldraw[fill=white,draw=tubeColor,semithick] \tpath circle[radius=\pad];}}}
  \foreach \a/\b/\st/\bend in {#3}{\IfStrEq{\st}{n}{\draw[thick] (v\a) to[bend left=\bend] (v\b);}{\decedge{\st}{v\a}{v\b}{bend left=\bend}{0}}}
  \foreach \v/\x/\y in {#2}{\IfStrEq{\v}{0}{\filldraw[fill=white,draw=black,thick] (v\v) circle (2.6pt);}{\fill[color=tubev\v] (v\v) circle (\tubedot);}}
\end{tikzpicture}}}
\newcommand{\tubetwo}[1]{{\renewcommand{\tubedot}{3.7pt}\tubeminor[.4]{1/0/0,2/1.1/0}{1/2/n/0}{#1}}}
\newcommand{\tubechain}[1]{{\renewcommand{\tubedot}{3.7pt}\tubeminor[.4]{1/0/0,2/1.1/0,3/2.2/0}{1/2/n/0,2/3/n/0}{#1}}}

\makeatletter
\newcommand{\appsub}[2]{%
    \subsection{#2}\label{#1}%
    \immediate\write\@auxout{\string\expandafter\string\gdef\string\csname\space apptitle@#1\string\endcsname{\detokenize{#2}}}%
}
\newcommand{\apptitle}[1]{\leavevmode\@ifundefined{apptitle@#1}{??}{\csname apptitle@#1\endcsname}}
\makeatother
\makeatletter
\def\paragraph{\@startsection{paragraph}{4}{\parindent}{.6\baselineskip \@plus .2\baselineskip \@minus .1\baselineskip}{-1em}{\normalfont\normalsize\bfseries}}%
\makeatother
\theoremstyle{definition}

\theoremstyle{remark}

\renewcommand{\d}{\mathrm{d}}
\newcommand{\res}{\text{Res}}

\newcommand{\vep}{\varepsilon}

\newcommand{\csf}{\mathsf{c}}

\newcommand{\nn}{\nonumber}

\newcommand{\frw}{\mathrm{FRW}}
\newcommand{\ds}{\mathrm{dS}}
\renewcommand{\flat}{\mathrm{flat}}

\newif\ifarxiv\arxivtrue%
\providecommand{\bigtimes}{\mathop{\vcenter{\hbox{\large$\times$}}}\nolimits}%
\newcommand{\regpair}[6][1]{\adjustbox{valign=c}{\begin{tikzpicture}[scale=#1,line width=.7pt]
    \foreach \a in {140,220}{\draw[gray!60,dashed] (0,0)++(\a:.27) -- ++(\a:.28);}
    \foreach \a in {40,-40}{\draw[gray!60,dashed] (1.5,0)++(\a:.27) -- ++(\a:.28);}
    \IfStrEq{#2}{p}{%
        \draw[#3,double,double distance=1.1pt] (.2,.14) -- (1.3,.14);
        \draw[#3,double,double distance=1.1pt] (.2,-.14) -- (1.3,-.14);
    }{%
        \foreach \y in {.14,-.14}{\draw (.2,\y) -- (1.3,\y); \draw[-{Latex[length=4.5pt]}] (.2,\y) -- (.84,\y);}
    }
    \foreach \y in {-.055,0,.055}{\fill (.75,\y) circle (.013);}
    \draw[#3,fill=#3!12!white] (0,0) circle (.27);
    \draw[#4,fill=#4!12!white] (1.5,0) circle (.27);
    \node[#3,font=\small,inner sep=0pt] at (0,0) {#5};
    \node[#4,font=\small,inner sep=0pt] at (1.5,0) {#6};
\end{tikzpicture}}}
\usepackage{afterpage}
\newskip\defaultfootins \defaultfootins=\skip\footins
\begin{document}
\preprint{QMUL-PH-26-43}

\title{An Exact Formula for Near-de Sitter Wavefunction Symbols}
\author{Andrew J.~McLeod\orcidlink{0000-0001-7685-2929}}
\email{andrew.mcleod@ed.ac.uk}
\affiliation{%
    Higgs Centre for Theoretical Physics,
    School of Physics and Astronomy,
    The University of Edinburgh,
    Edinburgh EH9 3FD, Scotland, UK
}
\author{Andrzej Pokraka\orcidlink{0000-0003-1186-4624}}
\email{a.m.pokraka@uva.nl}
\affiliation{%
        Institute of Theoretical Physics,
        University of Amsterdam,
        Amsterdam, 1098 XH, The Netherlands
}
\author{Lecheng Ren\orcidlink{0000-0002-0846-8017}}
\email{lecheng.ren@qmul.ac.uk}
\affiliation{%
    Centre for Theoretical Physics,
    Department of Physics and Astronomy,
    Queen Mary University of London, E1 4NS, UK
}
\begin{abstract}
    We present a closed-form expression for the symbol of wavefunction coefficients for conformally coupled scalars in power-law FRW cosmologies. This result holds for any graph (both tree and loop level), to all orders in the expansion around de Sitter space. It takes the form of a sum over all flags of acyclic minors of the graph, after the graph has been extended by adding a vertex at infinity. 
    We derive this formula from the graphical coaction, and show how to upgrade it to function level in terms of multiple polylogarithms.
\end{abstract}

\maketitle
\afterpage{\global\skip\footins=\defaultfootins}
\allowdisplaybreaks

\section{Introduction}
Some of the most fruitful developments in theoretical physics have grown out of the discovery of exact, all-multiplicity results.
A now-classic example is provided by the Parke--Taylor formula for tree-level maximally helicity-violating (MHV) gluon scattering amplitudes~\cite{Parke:1986gb}, whose unexpected simplicity paved the way for modern on-shell methods~\cite{Witten:2003nn, Britto:2005fq}.
More recently, all two-loop MHV amplitudes in planar $\mathcal{N}=4$ super-Yang--Mills theory were obtained~\cite{Caron-Huot:2011zgw} at the level of their symbol~\cite{Goncharov:2010jf}, which distils the analytic structure of multiple polylogarithms (MPLs) into a simple algebraic object.
Studying the symbol of such amplitudes (as well as their coaction, from which the symbol descends~\cite{Gonch2, Brown:2011ik, Duhr:2012fh}) has since uncovered a wealth of unexpected structure, spurring a decade of progress in both differential-equation and bootstrap methods~\cite{Dixon:2011pw,Caron-Huot:2011dec,Golden:2013xva, Henn:2013pwa,Lee:2014ioa,Golden:2014pua,Brown:2015fyf,Caron-Huot:2016owq,Drummond:2017ssj,Abreu:2017enx,Caron-Huot:2018dsv,Gehrmann:2018yef,Caron-Huot:2019bsq,Caron-Huot:2020bkp,Dixon:2021tdw,Arkani-Hamed:2022rwr,Dixon:2022xqh}.
In recent years, an analogous program has taken shape in primordial cosmology, which seeks to understand how basic physical principles such as locality and unitarity govern the equal-time correlation functions that seed large-scale structure~\cite{Arkani-Hamed:2017fdk, Goodhew:2020hob, Benincasa:2020aoj,Benincasa:2021qcb,Melville:2021lst, Goodhew:2021oqg, Arkani-Hamed:2023kig}.
However, while differential equations and recursions allow these quantities to be computed order by order~\cite{Arkani-Hamed:2023kig, De:2023xue, He:2024olr, Fevola:2024nzj, Baumann:2025qjx, Capuano:2025ehm}, closed-form results at all multiplicity remain scarce, particularly away from de Sitter space.

In this Letter, we derive a new all-multiplicity result for cosmological wavefunction coefficients, obtaining a closed-form expression for their symbols in near-de Sitter backgrounds. Our result applies to conformally coupled theories with polynomial interactions, for universes with scale factor $a(\eta)=(\eta/\eta_0)^{-(1+\varepsilon)}$, where $\eta\in(-\infty,0]$ is the conformal time. For different values of $\varepsilon$, this scale factor can model a variety of scenarios, including flat, radiation-dominated, and matter-dominated universes. In the present paper, we treat  $\varepsilon$ as a complex number whose value can be expanded around zero~\cite{Arkani-Hamed:2017fdk, Arkani-Hamed:2023kig, De:2023xue}, which describes a universe that is approximately de Sitter. 

Cosmological correlators can be computed by evaluating the wavefunction coefficients $\psi_\G$ associated with all contributing Feynman graphs $\G$.
These quantities depend on the external energies $X_v$ that flow from each vertex $v$ to the boundary, and on the internal energies $Y_e$ that flow through each internal edge.%
\footnote{
    By energy, we mean the modulus of a spatial momentum vector in $d$ dimensions.
}
For generic $\vep$, they are given by integrals over the flat-space wavefunction~\cite{Arkani-Hamed:2023kig}:
\begin{equation} \label{eq:psiIntro}
    \psi_\G^\frw{=}\int_{x_v\ge0}\prod_v\d x_v\,x_v^{\alpha_v}\;\psi_\G^\flat( \{X_v + x_v, Y_e\})\,,
\end{equation}
where $\alpha_v=(4-p_v)(1+\vep)-1$ in $d=3$ spatial dimensions, $p_v$ is the valency of the vertex $v$, and $\psi_\G^\flat$ is the wavefunction coefficient of the same graph in flat space. The functions $\psi_\G^\flat$ are rational, and can be computed using old-fashioned perturbation theory; equivalently, they are given by the canonical form of the cosmological polytope~\cite{Arkani-Hamed:2017fdk, Arkani-Hamed:2017tmz}.
While, in general, these integrals evaluate to complicated hypergeometric functions, they can be expressed in terms of MPLs at each order when expanded around $\alpha_v=0$. 
As such, many of the salient properties of cosmological correlators in approximately de Sitter universes are captured by the symbols of the MPLs that appear in this expansion.

Making use of the graphical coaction of~\cite{McLeod:2026jpz,McLeod:2026kpo}, we find that these symbols can be written in a remarkably simple form, which we first state for cubic graphs and later extend to higher valency. In terms of the rescaled coefficients $\tilde\psi_\G{=}\big(\prod_e2Y_e\big)\psi_\G$, they are given at every order in the expansion around $\alpha_v=0$ by
\begin{equation} \label{eq:flagRule}
    \Sym\big[\tilde\psi_\G^\frw\big]
    {=}\sum_{B\subseteq \mathcal{E}_\G}(-1)^{|B|}
    \!\!\!\!\!\!\!\!
    \sum_{\Fm_\bullet\in\text{flags}(\Qm_B)}
    \bigotimes_{k=1}^{n}\mathcal{L}_{\Fm_{k-1}\Fm_k}
    \,,
\end{equation}
where the outer sum runs over all subsets $B$ of the set $\mathcal{E}_\G$ of edges of $\G$, and $\Qm_B$ are polyhedral cells in the space of integration variables that are carved out by the propagators in $\G{\setminus}B$.
The inner sum runs over the complete flags of $\Qm_B$, each of which is a chain of faces $\Qm_B=\Fm_0,\Fm_1,\dots,\Fm_n$ that descend (one dimension at a time) from $\Qm_B$ to one of its vertices, where $n=|\V_\G|$ is the number of vertices of $\G$. In essence, each complete flag represents a maximal sequence of cuts. 
Figure~\ref{fig:flags2} illustrates the cells and flags for the two-site chain, in terms of decorated graphs that have been extended by an extra vertex (as we explain in the next section). 

The key quantities in~\eqref{eq:flagRule} are the dressed letters $\mathcal{L}_{\Fm_{k-1}\Fm_k}$, which arise every time we descend from the current face $\Fm$ to one of its facets $\Fm'$. This dressed letter is given by
\begin{equation} \label{eq:dressedLetter}
    \mathcal{L}_{\Fm\Fm'}{=}L_{\Fm\Fm'}\otimes\frac{1}{1-\Lambda_{\Fm'}}\,,
\end{equation}
where $L_{\Fm\Fm'}$ is the logarithm of a ratio of two energies, and $\Lambda_{\Fm'}$ is a sum of logarithms of the energies of $\Fm'$, weighted by the exponents $\alpha_v$. $1/(1-\Lambda)$ stands for the geometric series $\sum_{m\ge0}\Lambda^{\otimes m}$, and represents the fact that any number of logarithms from $\Lambda_{\Fm'}$ can appear in the symbol, at different orders in $\alpha_v$.
At leading order,~\eqref{eq:dressedLetter} reduces to the letter $L_{\Fm\Fm'}$, and~\eqref{eq:flagRule} reproduces the de Sitter symbol.

In the strict de Sitter limit, a number of closed-form results already exist.
A formula for the symbol of any wavefunction coefficient was proposed in~\cite{Arkani-Hamed:2017fdk}, and recursive constructions were derived in~\cite{Hillman:2019symbol, He:2024olr}.
Bootstrap approaches have also been utilized to compute wavefunction coefficients~\cite{Capuano:2025cmc, Capuano:2026gca, Paranjape:2026cbc, Glazer:2026cau}, and chain graphs and one-loop polygon graphs are known at function level~\cite{Ferro:2026qli, Ferro:2026pol}.
Even away from de Sitter space, the symbols that appear in the $\alpha_v$ expansion can be computed order by order from the kinematic-flow equations~\cite{Arkani-Hamed:2023kig, He:2024olr, Larkin:2026dts}.
However,~\eqref{eq:flagRule} gives these symbols in closed form, to all orders in $\alpha_v$, in terms of the geometry of the cells $\Qm_B$.

In fact, the construction we describe goes beyond the symbol. In appendix~\ref{app:reorganized}, we provide the expansion of the physical integration contour in terms of the basis of cut contours that appear in the coaction, in terms of coefficients given by lattice sums over cones. This means that the wavefunction coefficients $\psi_\G^\frw$ are also determined as functions once the basis periods are known.
In appendix~\ref{app:details}, we use this to write the FRW wavefunction coefficients as a sum of MPLs.

\section{Unpacking the Master Formula}\label{sec:rule}
{\let\extgraph\figextgraph
\let\exttwo\figexttwotubed
\tikzset{flagtube/.style={draw=gray!80,line width=.7pt},flaggraph/.style={gray!80}}
\input{fig_flags_prl_col}}

Because an expanding universe breaks time-translation invariance, energy is not conserved. Instead, expanding each time-dependent coupling into frequencies, $(-\eta)^{-1-\alpha_v}\propto\int_0^\infty\d x_v\,x_v^{\alpha_v}e^{x_v\eta}$, simply shifts the external energy at each flat-space vertex by $x_v$, giving Eq.~\eqref{eq:psiIntro}. 
The flat-space coefficient is itself just a sum of products of propagators, where each propagator corresponds to a tube $\tau$ (a connected subgraph of $\G$)~\cite{Arkani-Hamed:2023kig, Glew:2025ypb}: 
\begin{equation} \label{eq:singular_divisors}
    B_\tau=\sum_{v\in\V_\tau}(x_v{+}X_v)+\sum_{e\in\mathcal E_\tau}Y_e\,,
\end{equation}
where $\V_\tau$ are the vertices in $\tau$ and $\mathcal E_\tau$ are the edges that cross the boundary of $\tau$, counted once per crossing~\cite{Arkani-Hamed:2017fdk}. 

In fact, the specific form of $\smash{\tilde\psi^\flat_\G}$ can be specified entirely in terms of positivity conditions. 
First, for each set $B$ of edges, we define the \emph{positive cell} $\Qm_B$ by
\begin{equation} \label{eq:positiveCell}
    \Qm_B
    {=}\{\vec x:\ B_\tau{\ge}0\ \text{for $\tau$ in }\G{\setminus} B\}\,.
\end{equation}
Each such cell has a canonical form $\Omega(\Qm_B)$ with simple poles on its facets~\cite{Arkani-Hamed:2017tmz}.
The integrand in~\eqref{eq:psiIntro} is nothing more than the sum over all edge sets $B$ with sign $(-1)^{|B|}$~\cite{Glew:2025ypb}:
\begin{equation} \label{eq:canonicalSum}
    \sum_B(-1)^{|B|}\,\Omega(\Qm_B)
    {=}\tilde\psi_\G^\flat(\{ X_v {+} x_v, Y_e\})\,\d^n\vec x
    \,.
\end{equation}
For instance, for the two-site chain, which has a single edge $e$, \eqref{eq:canonicalSum} reads
\begin{equation} \label{eq:twoSiteSplit}
    \tilde\psi^\flat_{\tubetwo{}}
    {=}\frac{1}{B_{\tubetwo{2/(v1)--(v2)}}\,B_{\tubetwo{1/(v1)}}}
    {+}\frac{1}{B_{\tubetwo{2/(v1)--(v2)}}\,B_{\tubetwo{1/(v2)}}}
    {-}\frac{1}{B_{\tubetwo{1/(v1)}}\,B_{\tubetwo{1/(v2)}}}\,
\end{equation}
where the first two terms come from $\Omega(\Qm_\varnothing)$ and the last from $\Omega(\Qm_{\{e\}})$.

The sum over edge sets $B$ in~\eqref{eq:canonicalSum} explains the outer sum in~\eqref{eq:flagRule}.
To unpack the inner sum, we next consider the faces of $\Qm_B$, which occur where one or more of the propagators $B_\tau$ vanish.
On each face, the vanishing propagators force certain \emph{regions} of the graph to conserve energy---namely, the energy shift $\sum x_v$ within a region balances the energy carried away by the lines that leave it.

To track these energy-conserving regions, we introduce the extended graph $\hat\G$, which adds a new vertex $0$ to $\G$, representing the spacetime background. We connect this new vertex to every one of the original vertices by an edge.
An \emph{extended minor} $\Fm$ then decorates every edge of $\hat\G$ as
\begin{align} \label{eq:decorations}
    \text{pinched}\ \decgraph[.6]{1/0/0,2/1.1/0}{1/2/p/0}{}\,,\quad
    \text{broken}\ \decgraph[.6]{1/0/0,2/1.1/0}{1/2/b/0}{}\,,\quad
    \text{or oriented}\ \decgraph[.6]{1/0/0,2/1.1/0}{1/2/r/0}{}\,,
 \end{align}
such that there are no directed cycles after all pinched edges have been contracted, and every edge connected to $0$ is either pinched or oriented towards $0$.
These extended minors give us a graphical way to encode the regions within which energy is conserved---each pinched edge connects two vertices of the same region, while an oriented edge represents a flow of energy between regions in the direction of the arrow. A broken edge transfers no energy between its ends; instead, each end carries away an energy $Y_e$, as if both vertices were instead connected to an external line. The broken edges are precisely the edges $B$ that label each cell.

More formally, we define the \emph{regions} $\Rsf_\Fm$ of each minor as the connected parts of $\hat\G$ that remain after all oriented and broken edges have been removed. The vertices in the region $\rsf_0$ that contains $0$ are free, in the sense that they can freely exchange energy with the background; correspondingly, the associated coordinates $x_v$ are unbounded. On this face, the energy conservation of each region $\rsf\neq\rsf_0$, with vertex set $\mathcal V_\rsf$, reads
\begin{align}
    E_\rsf {=} \sum_{v\in \mathcal{V}_\rsf}X_v{+}\sum_{e\in\mathcal E_\rsf}\sigma_eY_e {=} - \sum_{v\in \mathcal{V}_\rsf}x_v\,,
    \label{eq:regionEquations}
\end{align}
where $\mathcal E_\rsf$ are the non-pinched edges of $\G$ that end on any of the vertices in $\mathcal V_\rsf$ (counted once per end); we assign $\sigma_e=+1$ if the edge is broken or oriented out of $\rsf$, and $\sigma_e=-1$ if it is oriented into $\rsf$.%
\footnote{
At loop level, it is possible for both ends of a broken edge to be in $\rsf$; this contributes $2Y_e$.}
Each region other than $\rsf_0$ thus imposes one condition, implying that the face has dimension $n+1-|\Rsf_\Fm|$.
Equivalently, these faces coincide with the locus where the propagators of a \emph{cut tubing} vanish~\cite{Glew:2025ypb, McLeod:2026jpz}.
As an example, Figure~\ref{fig:flags2} shows the two cells of the two-site chain, with each face labeled by its extended minor.

The minor in which every edge of $\hat\G\setminus B$ is pinched has the single region $\rsf_0$ and is the cell $\Qm_B$ itself.
At the other extreme, a \emph{vertex} $\vm$, a minor without pinched edges in which the edges of $\G\setminus B$ are acyclically oriented, labels a vertex of $\Qm_B$, where each vertex of $\G$ forms a region of its own and $x_v = -E_{\rsf_v}$. 
For example, the following vertex of the two-site chain, drawn with its cut tubing, puts two propagators on shell,
\begin{equation} \label{eq:twoSiteTubing}
    {\colorlet{tubev1}{tailColor}\colorlet{tubev2}{headColor}\tubeminor[.7]{1/0/0,2/1.1/0,0/.55/.95}{1/2/r/0,1/0/r/0,2/0/r/0}{2/(v1)--(v2),1/(v1)}}\,:\quad
    \begin{aligned}
    B_{\tubetwo{1/(v1)}}&{=}x_1{+}X_1{+}Y{=}0\,,\\
    B_{\tubetwo{2/(v1)--(v2)}}&{=}x_1{+}x_2{+}X_1{+}X_2{=}0\,,
    \end{aligned}
\end{equation}
so that $x_1=-(X_1+Y)=-{\color{tailColor}E_1}$ and $x_2=-(X_2-Y)=-{\color{headColor}E_2}$.

Finally, we introduce the notion of a \emph{split} $\Fm\lessdot\Fm'$, which corresponds to dividing one of the {\color{splitColor}regions} of $\Fm$ into a {\color{tailColor}tail} and a {\color{headColor}head}, and orienting every pinched edge between them from {\color{tailColor}tail} to {\color{headColor}head}, giving rise to $\Fm'$.
Geometrically, the face of $\Fm'$ is a facet of the face of $\Fm$, and in terms of the integrand, a split imposes one more on-shell condition~\eqref{eq:regionEquations}, that of the tail.
For example,
\begin{equation} \label{eq:splitExamples}
    \exttwoC{p}{p}{p}{splitColor}{splitColor}{splitColor}{\lessdot}\exttwoC{p}{r}{r}{tailColor}{tailColor}{headColor}
    \quad\mathrm{and}\quad
    \exttwoC{p}{r}{r}{splitColor}{splitColor}{black}{\lessdot}\exttwoC{r}{r}{r}{tailColor}{headColor}{black}
\end{equation}
are two splits of the two-site chain; the first puts the region of both vertices on shell, and the second its tail (the \textcolor{tailColor}{magenta} vertex of~\eqref{eq:twoSiteTubing}).

The \emph{flags} of~\eqref{eq:flagRule} are the maximal chains of splits from the cell $\Qm_B$ to one of its vertices, that is, the orders in which $n$ on-shell conditions can be imposed, from the uncut integrand at $\Qm_B$ to a maximal cut.
The $k$th split contributes the dressed letter~\eqref{eq:dressedLetter}, with
\begin{equation} \label{eq:stepLetter}
    L_{\Fm\Fm'}{=}\slog[\Big]{\frac{\color{headColor}E_{\rm h}}{\color{tailColor} E_{\rm t}}}
    \quad \mathrm{and}\quad
    \Lambda_\Fm{=}\sum_{\rsf\in\Rsf_\Fm\setminus\rsf_0}
        \alpha_\rsf\slog{E_\rsf}\,,
\end{equation}
where $\alpha_\rsf=\sum_{v\in\mathcal V_\rsf}\alpha_v$, the region of $0$ has the energy $E_{\rsf_0}=1$, and the double bracket is shorthand for the logarithm of its argument, $\slog{a}=\log a$.
For example, the flag $\exttwoC[.45]{p}{p}{p}{black}{black}{black}\lessdot\exttwoC[.45]{p}{r}{r}{black}{black}{black}\lessdot\exttwoC[.45]{r}{r}{r}{black}{black}{black}$, formed by the two splits of~\eqref{eq:splitExamples}, has the dressed letters
\begin{equation} \label{eq:letterExamples}
    \begin{aligned}
    &\slog[\Big]{\frac{\mathcolor{headColor}{1}}{\mathcolor{tailColor}{X_1{+}X_2}}}
        \otimes\frac{1}{1{-}(\alpha_1{+}\alpha_2)\slog{X_1{+}X_2}}\,,
    \\
    &\slog[\Big]{\frac{\mathcolor{headColor}{X_2{-}Y}}{\mathcolor{tailColor}{X_1{+}Y}}}
        \otimes\frac{1}{1{-}\alpha_1\slog{X_1{+}Y}{-}\alpha_2\slog{X_2{-}Y}}\,.
    \end{aligned}
\end{equation}
Since the letters $L_{\Fm\Fm'}$ are free of $\alpha_v$, setting every $\Lambda_\Fm$ to zero gives the de Sitter symbol at leading order, in which no word is produced by two different flags.%
\footnote{\label{fn:conjecture}%
    This, and the fact that the extended minors are the faces of the polyhedra $\Qm_B$, is proved in Apps.~\ref{app:faces} and~\ref{app:words}.
}
Moreover, by~\eqref{eq:regionEquations}, every energy in the letters of a flag is, up to sign, a sum of coordinates of the vertex at which the flag ends.

\section{Examples}\label{sec:examples}

We now illustrate Eq.~\eqref{eq:flagRule} in some simple examples, to highlight some of its important features. 
The symbol of any graph, together with the numbers of flags and words of every cell, can be generated with the web application at \webappAlt\ or with the ancillary files.
Beyond the symbol, the full functions can be generated using the code in the repository 
\repolink, which follows the strategy outlined in appendix~\ref{app:details}. 

\paragraph{The two-site chain.}
Recall that the two-site chain has one edge $e$, and hence two cells.  
The flags for these cells are shown on the right side of Fig.~\ref{fig:flags2}; four flags exist for $\Qm_\varnothing$, and two for $\Qm_{\{e\}}$.
Reading the letters and the series off the minors along each path,~\eqref{eq:flagRule} gives
\begin{align} \label{eq:twoSiteAllOrders}
    \Sym\big[\tilde\psi^\frw_{\tubetwo{}}\big]
    &{=}\slog[\bigg]{\frac{\mathcolor{headColor}{1}}{\exttwoE[1]{r}{r}{p}}}{\otimes}\frac{1}{1{-}\exttwoE{r}{r}{p}}{\otimes}\slog[\bigg]{\frac{\mathcolor{headColor}{1}}{\exttwoE[2]{r}{r}{r}}}{\otimes}\frac{1}{1{-}\exttwoE{r}{r}{r}}
    \\
    &{-}\slog[\bigg]{\frac{\mathcolor{headColor}{1}}{\exttwoE[1]{b}{r}{p}}}{\otimes}\frac{1}{1{-}\exttwoE{b}{r}{p}}{\otimes}\slog[\bigg]{\frac{\mathcolor{headColor}{1}}{\exttwoE[2]{b}{r}{r}}}{\otimes}\frac{1}{1{-}\exttwoE{b}{r}{r}}
    \nn\\
    &{+}\slog[\bigg]{\frac{\mathcolor{headColor}{1}}{\exttwoE[12]{p}{r}{r}}}{\otimes}\frac{1}{1{-}\exttwoE{p}{r}{r}}{\otimes}\slog[\bigg]{
        \frac{\exttwoH[2]{r}{r}{r}}{\exttwoE[1]{r}{r}{r}}
    }
    {\otimes}\frac{1}{1{-}\exttwoE{r}{r}{r}}
    {+}(1{\leftrightarrow}2)
    \nn
    \,.
\end{align}
Here, a minor with a coloured region stands for the energy~\eqref{eq:regionEquations} of that region, such as $\exttwoE[2]{r}{r}{r}=X_2-Y$, and a minor without one stands for its series~\eqref{eq:stepLetter}, such as $\exttwoE{r}{r}{r}=\alpha_1\slog{X_1+Y}+\alpha_2\slog{X_2-Y}$.
The \textcolor{headColor}{teal} $1$'s correspond to the energy of the region of $0$.

\paragraph{The three-site chain.}
The three-site chain shows what happens at a vertex where more facets meet than the dimension requires.
Its cell $\Qm_\varnothing$ has six facets, one for each tube, and four vertices, one for each orientation of the original two edges (recall that every oriented edge attached to $0$ points into $0$).
For instance, at the vertex labeled by $\smash{\scalebox{.85}[.8]{\extgraph[.5]{1/0/0,2/1.1/0,3/2.2/0,0/1.1/.8}{1/2/l/0,2/3/r/0,1/0/r/0,2/0/r/0,3/0/r/0}}}$, four propagators vanish, which is possible in three dimensions because they satisfy
\begin{equation} \label{eq:fourPropagators}
    B_{\tubechain{1/(v2)}}
    + B_{\tubechain{3/(v1)--(v3)}} 
    = B_{\tubechain{2/(v1)--(v2)}}
    + B_{\tubechain{2/(v2)--(v3)}}
    \,.
\end{equation}
Due to this relation, three of these propagators suffice to fix the vertex, and there are two ways to choose them as a cut tubing,
\begin{equation} \label{eq:twoCutTubings}
    \tubeminor[.55]{1/0/0,2/1.1/0,3/2.2/0,0/1.1/.8}{1/2/l/0,2/3/r/0,1/0/r/0,2/0/r/0,3/0/r/0}{3/(v1)--(v3),2/(v1)--(v2),1/(v2)}
    \qquad
    \tubeminor[.55]{1/0/0,2/1.1/0,3/2.2/0,0/1.1/.8}{1/2/l/0,2/3/r/0,1/0/r/0,2/0/r/0,3/0/r/0}{3/(v1)--(v3),2/(v2)--(v3),1/(v2)}
    \,.
\end{equation}
However, since flags and their letters are defined through the regions of the minors alone, this choice affects neither.
For example, the flag
\begin{equation} \label{eq:chainFlagMinors}
    \extgraphC[.6]{1/0/0/black,2/1.1/0/black,3/2.2/0/black,0/1.1/.8/black}{1/2/p/black,2/3/p/black,1/0/p/black,2/0/p/black,3/0/p/black}
    \lessdot
    \extgraphC[.6]{1/0/0/tailColor,2/1.1/0/tailColor,3/2.2/0/tailColor,0/1.1/.8/headColor}{1/2/p/tailColor,2/3/p/tailColor,1/0/r/black,2/0/r/black,3/0/r/black}
    \lessdot
    \extgraphC[.6]{1/0/0/tailColor,2/1.1/0/tailColor,3/2.2/0/headColor,0/1.1/.8/black}{1/2/p/tailColor,2/3/r/black,1/0/r/black,2/0/r/black,3/0/r/black}
    \lessdot
    \extgraphC[.6]{1/0/0/headColor,2/1.1/0/tailColor,3/2.2/0/black,0/1.1/.8/black}{1/2/l/black,2/3/r/black,1/0/r/black,2/0/r/black,3/0/r/black}
\end{equation}
which ends at the above vertex, contributes the word
\begin{equation} \label{eq:chainFlag}
    \slog[\bigg]{\frac{\mathcolor{headColor}{1}}{\extthreeE[123]{p}{p}{r}{r}{r}}}
    {\otimes}\slog[\bigg]{\frac{\extthreeH[3]{p}{r}{r}{r}{r}}{\extthreeE[12]{p}{r}{r}{r}{r}}}
    {\otimes}\slog[\bigg]{\frac{\extthreeH[1]{l}{r}{r}{r}{r}}{\extthreeE[2]{l}{r}{r}{r}{r}}}
\end{equation}
to the de Sitter symbol. Its full contribution to the near-de Sitter expansion follows from replacing each of these letters with the corresponding dressed letter~\eqref{eq:dressedLetter}.

\input{fig_triangle_cell}
\paragraph{The one-loop triangle.}
For the triangle, the cell $\Qm_\varnothing$ has seven facets (one for each connected set of vertices) and six vertices (the acyclic orientations of the triangle). These are depicted in Fig.~\ref{fig:triangleCell}.
At loop level, each of the terms in Eq.~\eqref{eq:flagRule} is computed as before. For example, the flag
\begin{equation} \label{eq:triangleFlagMinors}
    \extgraphC[.6]{1/0/0/black,2/1.2/0/black,3/.6/1.04/black,0/.6/.36/black}{1/2/p/black,2/3/p/black,1/3/p/black,1/0/p/black,2/0/p/black,3/0/p/black}
    \lessdot
    \extgraphC[.6]{1/0/0/tailColor,2/1.2/0/tailColor,3/.6/1.04/tailColor,0/.6/.36/headColor}{1/2/p/tailColor,2/3/p/tailColor,1/3/p/tailColor,1/0/r/black,2/0/r/black,3/0/r/black}
    \lessdot
    \extgraphC[.6]{1/0/0/tailColor,2/1.2/0/headColor,3/.6/1.04/headColor,0/.6/.36/black}{1/2/r/black,2/3/p/headColor,1/3/r/black,1/0/r/black,2/0/r/black,3/0/r/black}
    \lessdot
    \extgraphC[.6]{1/0/0/black,2/1.2/0/tailColor,3/.6/1.04/headColor,0/.6/.36/black}{1/2/r/black,2/3/r/black,1/3/r/black,1/0/r/black,2/0/r/black,3/0/r/black}
\end{equation}
first puts the whole triangle on shell, then splits off vertex $1$, and finally orients the remaining edge, contributing
\begin{equation} \label{eq:triangleFlag}
    \slog[\bigg]{\frac{\mathcolor{headColor}{1}}{\exttriE[123]{p}{p}{p}{r}{r}{r}}}
    {\otimes}\slog[\bigg]{\frac{\exttriH[23]{r}{p}{r}{r}{r}{r}}{\exttriE[1]{r}{p}{r}{r}{r}{r}}}
    {\otimes}\slog[\bigg]{\frac{\exttriH[3]{r}{r}{r}{r}{r}{r}}{\exttriE[2]{r}{r}{r}{r}{r}{r}}}
\end{equation}
to the de Sitter symbol. As before, the full expansion is given by replacing $L_{\Fm\Fm'} \to \mathcal{L}_{\Fm\Fm'}$. 

\section{Beyond cubic vertices}\label{sec:valency}

Equation~\eqref{eq:flagRule} holds whenever all exponents $\alpha_v$ are near zero, which is true for cubic graphs in $d=3$ (whose exponents all reduce to $\alpha_v=\varepsilon$).
Similar formulas for wavefunction coefficients with exponents near different integer values follow from contiguity relations. Namely, since $\partial_{X_v} \psi_\G^\flat=\partial_{x_v}\psi_\G^\flat$, integration by parts in~\eqref{eq:psiIntro} gives (for generic exponents)
\begin{equation} \label{eq:valencyShift}
    \psi_\G^\frw\big|_{\alpha_v-1}{=}{-}\frac{1}{\alpha_v}\,\frac{\partial}{\partial X_v}\,\psi_\G^\frw\big|_{\alpha_v}\,.
\end{equation}
We split the exponent $\alpha_v=3-p_v+(4-p_v)\vep$ into its integer and remaining part as $\alpha_v{=}a_v{-}k_v$, where
\begin{equation} \label{eq:valencySplit}
    a_v{=}(4{-}p_v)\,\vep\,,
    \qquad
    k_v{=}p_v{-}3\,.
\end{equation}
Applying Eq.~\eqref{eq:valencyShift} $k_v$ times at each vertex $v$ then gives us a more general formula
\begin{equation} \label{eq:valencyAll}
    \psi_\G^\frw\big|_{\{\alpha_v\}}{=}\prod_v\frac{\Gamma(\alpha_v{+}1)}{\Gamma(a_v{+}1)}\Big({-}\frac{\partial}{\partial X_v}\Big)^{k_v}\psi_\G^\frw\big|_{\{a_v\}}\,.
\end{equation}
Thus, the same sum over flags gives the symbols of the FRW wavefunction coefficients to all orders in $\vep$ for any $\G$.
The prefactor in~\eqref{eq:valencyAll} is the ratio of the factors $1/\Gamma(\alpha_v{+}1)$ that normalize the time-dependent couplings, which we omitted in~\eqref{eq:psiIntro} since they reduce to 1 for a cubic vertex at $\vep=0$.
Absorbing this prefactor into the normalization of the coupling, each vertex with $p_v>3$ simply acts as $(-\partial_{X_v})^{k_v}$, and the result stays finite as $a_v\to0$.

Equation~\eqref{eq:valencyAll} has interesting consequences for the transcendental weight of wavefunction coefficients involving higher-valency vertices. Since 
\begin{equation}
    -\partial_{X_v}\int_0^\infty\d x_v\,f(X_v{+}x_v)=f(X_v)\, ,
\end{equation} 
the first derivative with respect to each vertex energy removes the corresponding integration in~\eqref{eq:psiIntro} when $a_v= 0$. Since each of these integrations gives rise to a logarithm, each such derivative lowers the maximum transcendental weight of the wavefunction coefficient by one. More generally, it follows that the weight of every de Sitter wavefunction coefficient is bounded by the number of cubic vertices; similarly, the weight at order $\vep^k$ in the near-de Sitter expansion will be bounded by the number of cubic vertices plus $k$.
For instance, when all vertices are quartic one is left with the flat-space wavefunction coefficient, matching the fact that $\phi^4$ is conformal in four dimensions. 

The smallest non-trivial example is the two-site chain with one cubic and one quartic vertex, which is given by $-\partial_{X_2}$ of the cubic two-site coefficient:
\begin{align} \label{eq:phi3phi4}
    \adjustbox{valign=c}{\begin{tikzpicture}[x=.46cm,y=.56cm,font=\scriptsize]
        \draw[very thick] (-.8,1.15) -- node[above,inner sep=2pt] {$\eta=0$} (2.8,1.15);
        \coordinate (v1) at (0,0); \coordinate (v2) at (1.8,0);
        \draw (v1) -- (-.4,1.15) (v1) -- (.4,1.15);
        \draw (v2) -- (1.2,1.15) (v2) -- (1.8,1.15) (v2) -- (2.4,1.15);
        \draw[thick] (v1) -- node[below,inner sep=2.5pt] {$Y$} (v2);
        \fill (v1) circle (1.6pt) node[below,inner sep=3pt] {$X_1$};
        \fill (v2) circle (1.6pt) node[below,inner sep=3pt] {$X_2$};
    \end{tikzpicture}}
    {=}\frac{1}{(X_2{+}Y)(X_2{-}Y)}\,\log\frac{X_1{+}X_2}{X_1{+}Y}\,.
\end{align}
As expected, we see this wavefunction coefficient has weight one, and that the quartic vertex contributes only via the rational prefactor.
This prefactor contains the energy $X_2{-}Y$ of vertex $2$ when it interacts last, which vanishes for collinear momenta at the edge of the physical region, but the logarithm vanishes there too, so the coefficient is singular only at the physical energies $X_1{+}X_2$, $X_1{+}Y$ and $X_2{+}Y$.

\section{Discussion}\label{sec:discussion}

The symbols of wavefunction coefficients for conformally coupled scalars in power-law FRW cosmologies take a strikingly simple form, and can be read off from flags that descend---one dimension at a time---through the faces of the positive cells $\Qm_B$. At each step, these flags contribute the dressed letter~\eqref{eq:dressedLetter}, whose geometric series encodes the near-de Sitter expansion of the symbol to all orders in $\vep$. While this result is most cleanly stated for cubic graphs, we have shown it also extends to graphs with any valency.

Organizing the near-de Sitter expansion in this way makes several properties manifest. First, it endows each term with a clear physical meaning, through the vertex $\vm$ at which its flag ends. Namely, each oriented edge in the minor labeling this vertex fixes the time ordering of the two interactions it joins (matching the picture one expects in old-fashioned perturbation theory) while its broken edges indicate which bulk-to-bulk propagators are replaced by bulk-to-boundary terms.
Unlike the terms that appear in the time-ordered expansion of the bulk integrals~\cite{He:2024olr, Fan:2024iek}, however---which diverge in the de Sitter limit---the sum of the flags that end at a given vertex of each positive cell is free of divergences.
Second, the regions of a flag are pairwise nested or disjoint, so energies whose regions cross never appear in the same word.
This compatibility rule reflects the hierarchical principle~\cite{Landshoff1966,pham,Hannesdottir:2022xki,Hannesdottir:2024cnn,Crisanti:2026cuf}, and makes manifest the cluster structures found for chains and one-loop polygons~\cite{Capuano:2025cmc, Capuano:2026gca, Paranjape:2026cbc, Ferro:2026qli, Ferro:2026pol, Glazer:2026cau}.
More generally, in all graphs we examined, the flags ending at a vertex $\vm$, grouped by their energies, are the vertices of the poset associahedron~\cite{Galashin:2021} of its time ordering, with $0$ coming last.
We leave the further exploration of these observations, as well as the implications of this sum-over-flags representation for in-in correlators, to future work.

\begin{acknowledgments}
We thank Ross Glew and Francisco Vaz\~ao for coordinating the submission of their work with ours.
AJM is supported by the Royal Society grant URF{\textbackslash}R1{\textbackslash}221233, and additionally acknowledges support from the European Research Council (ERC) under the European Union's Horizon Europe research and innovation program grant agreement 101163627 (ERC Starting Grant ``AmpBoot'').
AP is supported by the European Union (ERC, UNIVERSE PLUS, 101118787).
LR is supported by the Royal Society via a Newton International Fellowship.
\end{acknowledgments}

\newpage
\appendix

\section{Derivation from the coaction}\label{app:reorganized}

\paragraph{Contours, periods and forms.}
The wavefunction coefficient~\eqref{eq:psiIntro} is a twisted period~\cite{matsumoto,Mizera:2017rqa,Mastrolia:2018uzb,Caron-Huot:2021xqj}.
It is the pairing of the physical form $\vphi_\G$ on the right-hand side of~\eqref{eq:canonicalSum} with the physical contour $\gamma_\G=\mathbb R^n_{\ge0}$,
\begin{equation} \label{eqS:psiphys}
    \tilde\psi_\G^\frw{=}\int_{\gamma_\G}u_\G\,\vphi_\G\,,
    \qquad
    u_\G{=}\prod_vx_v^{\alpha_v}\,,
\end{equation}
with the kernel (twist) $u_\G$.
The physical subspaces of the twisted cohomology and homology~\cite{De:2024zic, McLeod:2026kpo} have bases of forms $\vphi_\g$ and of contours $\gamma_\g$ labelled by the bounded faces of the positive cells (App.~\ref{app:faces}): the extended minors $\g$ in which $0$ is a region on its own~\cite{Glew:2025ypb, McLeod:2026jpz}.
While $\Fm$ denotes any extended minor, we use lower-case letters $\f,\g,\h$ for bounded faces and $\Rsf_\g$ is the set of regions of a bounded face without the region $\{0\}$.
The basis contour $\gamma_\g$ is a signed sum over the cut tubings of $\g$~\cite{McLeod:2026jpz}: for each cut tubing it takes residues where the propagators of the tubing vanish, and then integrates over the bounded part $\Delta_\g$ of the cut, one simplex per region, given by~\eqref{eq:regionEquations} with $x_v\le0$.
The form $\vphi_\g$ has logarithmic singularities on the same propagators and on the boundary of $\Delta_\g$.
Their periods are
\begin{equation} \label{eqS:periods}
    P_{\g\h}{=}\int_{\gamma_\g}u_\G\,\vphi_\h{=}\int_{\Delta_\g}\res_\g[u_\G\,\vphi_\h]\,,
\end{equation}
and vanish unless $\g \leq \h$ ($\h=\g$ or $\h$ is reachable from $\g$ by splits).

Decomposing the physical contour and the physical form in these bases, the wavefunction coefficient becomes 
\begin{equation} \label{eqS:cPb}
    \tilde\psi_\G^\frw{=}\vec c\cdot\mathbf P\cdot\vec b{=}\sum_{\g,\h}c_\g\,P_{\g\h}\,b_\h\,,
\end{equation}
where $\vphi_\G{=}\sum_\g b_\g\,\vphi_\g$, and $\gamma_\G{=}\sum_\g c_\g\,\gamma_\g$ up to a contour on which every $\vphi_\h$ has zero period (App.~\ref{app:latticeProof}).
The periods contain all the dependence on the energies.
The canonical form of a cell is the sum of the forms of its vertices~\cite{Glew:2025ypb}, so that by~\eqref{eq:canonicalSum} $b_\vm=(-1)^{|B|}$ on the vertices of $\Qm_B$ and $b_\g=0$ on all other bounded faces.
The coefficients $c_\g$ are ratios of intersection numbers~\cite{McLeod:2026jpz}: they depend only on the $\alpha_v$ and have poles where sums of the $\alpha_v$ vanish.
They have a representation as a \emph{discrete} Laplace transform of a cone $K_\g$
(App.~\ref{app:latticeProof}),
\begin{equation} \label{eqS:lattice}
    c_\g{=}\frac{(-2\pi i)^{|\Rsf_\g|}}{|\Csf_\g|}\sum_{\vec t\in K_\g\cap\mathbb Z^{|\Rsf_\g|}_{\ge1}}e^{-2\pi i\sum_\rsf\alpha_\rsf t_\rsf}\,.
\end{equation}
Here, $|\Csf_\g|$ is the number of cut tubings of $\g$,%
\footnote{%
    A face can have more than one cut tubing, for example the vertex of the three-site chain in~\eqref{eq:twoCutTubings}; all of them impose the same conditions~\eqref{eq:regionEquations}.
}
$K_\g$ is the set of $\vec t\in\mathbb R^{|\Rsf_\g|}_{\ge0}$ with $t_{\rsf'}\ge t_\rsf$ for every oriented edge from $\rsf$ to $\rsf'$, and the sum is continued from $\mathrm{Im}\,\alpha_v<0$.
Furthermore, the leading term of $c_\g$ as $\alpha_v\to0$ is the \emph{continuous} Laplace transform of the same cone (App.~\ref{app:cone}),
\begin{equation} \label{eqS:laplace}
    c^{\rm lead}_\g{=}\frac{(-1)^{|\Rsf_\g|}}{|\Csf_\g|}\int_{K_\g}e^{-\sum_\rsf\alpha_\rsf t_\rsf}\,\d^{|\Rsf_\g|}\vec t\,,
\end{equation}
and every correction is proportional to a power of $i\pi$.

\paragraph{The symbol as a sum over walks.}
The coaction decomposes every period into periods of the same basis~\cite{McLeod:2026jpz},
\begin{equation} \label{eqS:coaction}
    \Delta P_{\g\h}{=}\sum_{\g\le\f\le\h}\frac{P_{\g\f}{\otimes}P_{\f\h}}{C_{\f\f}}\,,
    \quad
    C_{\g\g}{=}|\Csf_\g|\prod_{\rsf}\frac{\alpha_\rsf}{\prod_{v\in\V_\rsf}\alpha_v}\,.
\end{equation}
Here, $C_{\g\h}:=\la\check\vphi_\g \vert \vphi_\h\ra$ is the diagonal intersection matrix of the basis forms $\{\vphi_\g\}$ and their duals $\{\check{\vphi}_\g\}$~\cite{McLeod:2026jpz, McLeod:2026kpo}; the product runs over the regions of $\g$.
The entry $C_{\g\g}$ is also the leading term of $P_{\g\g}$ as $\alpha_v\to0$.

The symbol of weight $m$ is the part of the iterated coaction with $m$ entries of weight one.
Expanded around $\alpha_v=0$, a period $P_{\g\h}$ has a part of weight one only if $\h=\g$ or $\g\lessdot\h$ is a split.
Writing $W_1$ for this part~\cite{McLeod:2026kpo},
\begin{equation} \label{eqS:weight1}
    W_1[P_{\g\g}]{=}C_{\g\g}\,\Lambda_\g\,,
    \qquad
    W_1[P_{\g\h}]{=}C_{\g\g}\,\frac{\alpha_{\rm h}\alpha_{\rm t}}{\alpha_{\rm h}{+}\alpha_{\rm t}}\,L_{\g\h}\,,
\end{equation}
with $\Lambda_\g$ and the letter $L_{\g\h}$ given by~\eqref{eq:stepLetter}.
We collect these parts into the matrix of letters $\mathbf M=W_1[\mathbf P]\,\mathbf C^{-1}$, with the entries $M_{\g\g}=\Lambda_\g$ on the diagonal and $M_{\g\h}=(|\Csf_\g|/|\Csf_\h|)\,L_{\g\h}$ for a split.
Iterating~\eqref{eqS:coaction} gives the symbol of a period $\Sym_m[\mathbf P]=\mathbf M^{\otimes m}\cdot\mathbf C$: each of the first $m-1$ entries is $W_1[\mathbf P]\,\mathbf C^{-1}=\mathbf M$, and the last is $W_1[\mathbf P]=\mathbf M\,\mathbf C$.
With~\eqref{eqS:cPb},
\begin{equation} \label{eqS:walks}
    \Sym_m\big[\tilde\psi_\G^\frw\big]{=}\vec c^{\,\rm lead}{\cdot}\mathbf M^{\otimes m}{\cdot}\mathbf C{\cdot}\vec b\,.
\end{equation}
Only the leading terms~\eqref{eqS:laplace} of the contour coefficients enter, since powers of $i\pi$ drop out of the symbol.

Entry by entry,~\eqref{eqS:walks} is a sum over walks: sequences of $m$ steps from any bounded face $\g$ to a vertex, in which each step is either a \emph{loop}, which stays on a face, or a split.
The numbers of cut tubings play no role: along every walk they cancel between the coefficient of the first face, the splits and the intersection number of the last vertex.

For the two-site chain at weight two, the word $\slog{X_1{+}Y}\otimes\slog{X_2{-}Y}$ appears in two walks,
\begin{align*}
    &\frac{1}{\alpha_2(\alpha_1{+}\alpha_2)}\;
    \exttwo[.6]{r}{r}{r}\underset{\alpha_1\slog{X_1+Y}}{\leqdot}\exttwo[.6]{r}{r}{r}\underset{\alpha_2\slog{X_2-Y}}{\leqdot}\exttwo[.6]{r}{r}{r}
    \\
    {+}&\frac{-1}{\alpha_1{+}\alpha_2}\;
    \exttwo[.6]{p}{r}{r}\underset{-\slog{X_1+Y}}{\lessdot}\exttwo[.6]{r}{r}{r}\underset{\alpha_2\slog{X_2-Y}}{\leqdot}\exttwo[.6]{r}{r}{r}\,,
\end{align*}
where $\g\leqdot\h$ means that $\h$ is equal to $\g$ (a loop) or is a split of $\g$, each walk is preceded by the coefficient $c^{\rm lead}$ of its first face, and under each step we write the term of its entry of $\mathbf M$ that contributes to this word.
Neither product is an integer, but their sum $\alpha_1/(\alpha_1{+}\alpha_2)+\alpha_2/(\alpha_1{+}\alpha_2) = 1$ is.
The word then has the coefficient of the single flag that produces it, the first line of~\eqref{eq:twoSiteAllOrders}.

The same holds in general: walks have poles where sums of the $\alpha_v$ vanish, the same word appears in walks that start on different faces, and only their sum has no poles.
The next two paragraphs reorganize the sum so that the poles sit only at the end of each walk, where they cancel.

\paragraph{A vector for every extended minor.}
The splits of a walk of~\eqref{eqS:walks} divide regions other than the region $\rsf_0$ of $0$, since a bounded face has only $0$ in $\rsf_0$.
On the other hand, the coefficients $c^{\rm lead}_\g$ are sums over chains of splits from a cell to the bounded face $\g$ in which every split divides $\rsf_0$.
This motivates the definition of a \emph{descent} from any extended minor $\Fm$ to any bounded face $\f$: a chain of splits from $\Fm$ to $\f$ in which every split divides $\rsf_0$.
The face of $\Fm$ is unbounded in the directions of the vertices of $\G$ in $\rsf_0(\Fm)$, whose set we denote by $W_\Fm=\V_{\rsf_0(\Fm)}\setminus\{0\}$, and every split of a descent removes unbounded directions, until none is left.

The cone $K_\g$ of~\eqref{eqS:laplace} is a union of simplicial cones, one for every order $t_{\rsf_1}<\cdots<t_{\rsf_k}$ of its $k=|\Rsf_\g|$ variables that satisfies the inequalities of the oriented edges.
Each order gives a descent from the cell $\Qm_B$ to $\g$, where $B$ is the set of broken edges of $\g$: its $i$th split divides $\rsf_i$ off $\rsf_0$.
With the sign of~\eqref{eqS:laplace}, each simplicial cone contributes a product over the splits of its descent: a split $\Fm\lessdot\Fm'$ contributes $-1/\alpha_{W_\Fm}$, with the set $W_\Fm$ before the split and $\alpha_W=\sum_{v\in W}\alpha_v$.
For every extended minor we sum over the descents,
\begin{equation} \label{eqS:xi}
    \xi_\Fm(\f){=}\frac{1}{|\Csf_\f|}\sum_{\Fm=\Fm_0\lessdot\cdots\lessdot\Fm_k=\f}\ \prod_{i=1}^{k}\frac{-1}{\alpha_{W_{\Fm_{i-1}}}}\,.
\end{equation}
In particular, $\xi_\f(\f)=1/|\Csf_\f|$ for a bounded face, and $\xi_\Fm(\f)=0$ if there is no descent from $\Fm$ to $\f$.
We collect the numbers~\eqref{eqS:xi} of an extended minor $\Fm$ into the row vector $\vec\xi_\Fm:=\sum_{\g} \xi_\Fm(\g) \vec{e}_\g$, where the sum runs over the bounded faces and $\vec e_\g$ is the unit vector of $\g$.
Then, 
\begin{equation} \label{eqS:cells}
    \vec c^{\,\rm lead} 
    {:=} \sum_{\g} c_\g^\mathrm{lead} \vec{e}_\g 
    {=} \sum_{B\subseteq\mathcal E_\G}\vec\xi_{\Qm_B}\,.
\end{equation}
The vectors $\vec\xi_\Fm$ of the other extended minors are used in the next step.

For the two-site chain, the coefficient of $\exttwo[.6]{r}{r}{r}$ is the single descent
\begin{equation*}
    \exttwoC[.6]{p}{p}{p}{splitColor}{splitColor}{splitColor}
    \underset{\frac{-1}{\alpha_1+\alpha_2}}{\lessdot}
    \exttwoC[.6]{r}{r}{p}{tailColor}{splitColor}{splitColor}
    \underset{\frac{-1}{\alpha_2}}{\lessdot}
    \exttwoC[.6]{r}{r}{r}{black}{tailColor}{splitColor}\,,
\end{equation*}
where $\rsf_0$ is drawn in \textcolor{splitColor}{violet}, the tail of each split in \textcolor{tailColor}{magenta}, and the contribution of each split is written under it.
It is the coefficient of the first of the two walks above.

\paragraph{The exchange relation.}
Writing $\vec c^{\,\rm lead}$ as the sum of the vectors $\vec\xi_{\Qm_B}$ of the cells~\eqref{eqS:cells},~\eqref{eqS:walks} becomes
\begin{equation} \label{eqS:walksCells}
    \Sym_m\big[\tilde\psi_\G^\frw\big]
    {=} \sum_B\vec\xi_{\Qm_B} \cdot
    \mathbf M^{\otimes m} \cdot (\mathbf C\cdot\vec b)
    \,.
\end{equation}
All $\alpha_v$-poles of this equation are in the entries of the $\vec\xi_{\Qm_B}$.
The key reason for introducing the vectors $\vec\xi_{\Fm}$ for all extended minors is that they can be moved across every factor of $\mathbf M$ in~\eqref{eqS:walksCells}, which isolates the $\alpha_v$-poles in one factor on the right: the contraction with $\mathbf C\cdot\vec b$, at the end of each walk.

To do this, we assign a letter to every split between extended minors, where a split divides either $\rsf_0$ or another region,
\begin{equation} \label{eqS:N}
    \hat M_{\Fm\Fm}{=}\Lambda_\Fm\,,
    \qquad
    \hat M_{\Fm\Fm'}{=}L_{\Fm\Fm'}\quad(\Fm{\lessdot}\Fm')\,,
\end{equation}
with all other entries zero.
Then, for every extended minor $\Fm$,
\begin{equation} \label{eqS:exchange}
    \vec\xi_\Fm{\cdot}\mathbf M
    {=}\Lambda_\Fm\,\vec\xi_\Fm
    +\sum_{\Fm\lessdot\Fm'}L_{\Fm\Fm'}\,\vec\xi_{\Fm'}
    {=}\sum_{\Fm\leqdot\Fm'}\hat{M}_{\Fm\Fm'}\,\vec{\xi}_{\Fm'}
    \,.
\end{equation}
The proof is the divergence theorem on the union of the cones of the descents from $\Fm$ to a bounded face, whose facets are splits of $\Fm$ and pinches of the face (App.~\ref{app:walksToFlags}).
Applying~\eqref{eqS:exchange} to each of the $m$ factors of $\mathbf M$ in~\eqref{eqS:walksCells} yields
\begin{align} \label{eqS:chains}
    \Sym_m\big[\tilde\psi_\G^\frw\big]
    &=\sum_{B\subseteq\mathcal{E}_\G}
    \sum_{\Qm_B=\Fm_0\leqdot\cdots\leqdot\Fm_m}
    \!\!\!\!\!\!\!\!
    \hat M_{\Fm_0\Fm_1}{\otimes}\cdots
    \nn\\&\qquad\qquad
    \cdots {\otimes} \hat M_{\Fm_{m-1}\Fm_m}
    \,
    (\vec\xi_{\Fm_m} \cdot \mathbf{C}\cdot\vec b)
    \,.
\end{align}
The walks are now on extended minors, and every walk starts at a cell.
The $\alpha_v$ enter only through the loops and through the contraction $\vec\xi_{\Fm_m}\cdot\mathbf C\cdot\vec b$ at the end of a walk, which depends only on the last minor.
Evaluating the contraction (App.~\ref{app:walksToFlags}), one finds that only the walks that end at a vertex of their cell contribute: all others vanish or cancel in pairs between two cells, so that inside~\eqref{eqS:chains} the contraction may be replaced by
\begin{equation} \label{eqS:contraction}
    \vec\xi_{\Fm_m}\cdot\mathbf C\cdot\vec b
    \ \longrightarrow\
    (-1)^{|B|}\,\delta_{\Fm_m\in\mathrm{verts}(\Qm_B)}\,.
\end{equation}

\paragraph{The master formula.}
After the replacement~\eqref{eqS:contraction}, the sum~\eqref{eqS:chains} runs over the walks of $m$ steps from a cell $\Qm_B$ to one of its vertices.
A cell has dimension $n$ and every split lowers the dimension by one, so that such a walk has exactly $n$ splits and $m-n$ loops.
Its splits form a flag $\Qm_B{=}\Fm_0\lessdot\cdots\lessdot\Fm_n$ of~\eqref{eq:flagRule}, and with $m_j$ loops on $\Fm_j$ its word is
\begin{equation} \label{eqS:word}
    \bigotimes_{j=1}^{n}L_{\Fm_{j-1}\Fm_j}\otimes\Lambda_{\Fm_j}^{\otimes m_j}\,,
    \qquad
    m_1+\cdots+m_n{=}m-n\,;
\end{equation}
there are no loops on the cell, since $\Lambda_{\Qm_B}=0$.
In the sum over $m$ every $m_j\ge0$ runs independently, so that each factor of~\eqref{eqS:word} becomes $L_{\Fm_{j-1}\Fm_j}\otimes\sum_{m_j\ge0}\Lambda_{\Fm_j}^{\otimes m_j}$, the dressed letter~\eqref{eq:dressedLetter}, and the sum over the walks becomes the sum over the flags in~\eqref{eq:flagRule}.
The walks without loops, $m=n$, give the de Sitter symbol.

\newpage
\section{Additional details}\label{app:details}

This appendix collects the details that are left out of Sec.~\ref{sec:rule} and App.~\ref{app:reorganized}.
It has six parts:
\begin{center}
    \begin{tabular*}{\columnwidth}{@{}l@{\quad}p{0.72\columnwidth}@{\extracolsep{\fill}}r@{}}
        \ref{app:faces} & \raggedright\hyperref[app:faces]{\apptitle{app:faces}} & \hyperref[app:faces]{p.~\pageref*{app:faces}} \\
        \ref{app:words} & \raggedright\hyperref[app:words]{\apptitle{app:words}} & \hyperref[app:words]{p.~\pageref*{app:words}} \\
        \ref{app:cone} & \raggedright\hyperref[app:cone]{\apptitle{app:cone}} & \hyperref[app:cone]{p.~\pageref*{app:cone}} \\
        \ref{app:latticeProof} & \raggedright\hyperref[app:latticeProof]{\apptitle{app:latticeProof}} & \hyperref[app:latticeProof]{p.~\pageref*{app:latticeProof}} \\
        \ref{app:walksToFlags} & \raggedright\hyperref[app:walksToFlags]{\apptitle{app:walksToFlags}} & \hyperref[app:walksToFlags]{p.~\pageref*{app:walksToFlags}} \\
        \ref{app:functions} & \raggedright\hyperref[app:functions]{\apptitle{app:functions}} & \hyperref[app:functions]{p.~\pageref*{app:functions}} \\
    \end{tabular*}
\end{center}

\appsub{app:faces}{Faces of the positive cells}

Section~\ref{sec:rule} uses three properties of the positive cell $\Qm_B$ without proof.
First, the two descriptions in~\eqref{eq:positiveCell} agree.
Second, the faces of $\Qm_B$ are in bijection with the extended minors with broken set $B$, such that the facets of a face are the splits of its minor.
Third, on the face of a minor the coordinates of each region $\rsf$ without $0$ sum to $-E_\rsf$.
We prove them here.
We assume throughout that every edge energy $Y_e$ is positive, as it is for magnitudes of momenta. 
When one vanishes, the segment of the corresponding edge in~\eqref{eq:zonotope} would shrink to a point and different minors would label the same face.

\paragraph{The polyhedron $\Qm_B$.}
The cell $\Qm_B$ is defined by the inequalities on the propagators, but its faces are easier to find from the second description in~\eqref{eq:positiveCell}, as a Minkowski sum.
Here, we show that the two descriptions agree.

Let $\vec e_v$ be the unit vectors of $\vec x$-space.
The zonotope of~\eqref{eq:positiveCell} is the Minkowski sum of its centre $\vec p_B$ and of one segment for every edge of $\G\setminus B$,
\begin{align} \label{eq:zonotope}
    Z_B&{=}\vec p_B+\sum_{e=ab\notin B}Y_e\,[\vec e_a{-}\vec e_b,\,\vec e_b{-}\vec e_a]\,,
    \nn\\
    \vec p_B&{=}{-}\sum_vX_v\,\vec e_v-\sum_{e=ab\in B}Y_e\,(\vec e_a{+}\vec e_b)\,.
\end{align}

We first show that the inequalities on the propagators hold on the Minkowski sum $Z_B+\mathbb R^n_{\ge0}$.
For a vector $\vec s$ with one entry $s_v$ for every vertex, we write $f_{\vec s}(\vec x)=\vec s\cdot\vec x$ for the corresponding linear function.
Let $S$ be a set of vertices and $\vec s$ its indicator vector, with entry one at the vertices in $S$ and zero elsewhere, so that $f_{\vec s}(\vec x)=\sum_{v\in S}x_v$.
On the Minkowski sum, $f_{\vec s}$ is bounded from below by its minimum, which is the sum of its minima on the summands.
The minimum of $f_{\vec s}$ on the cone $\mathbb R^n_{\ge0}$ is zero, on the segment corresponding to an edge $e$ of $\G\setminus B$ it is $-Y_e$ if exactly one end of $e$ is in $S$ and zero otherwise, and at the centre $f_{\vec s}$ has the value $\vec s\cdot\vec p_B$.
Hence, $f_{\vec s}(\vec x)\ge\vec s\cdot\vec p_B-\sum_eY_e$ on the Minkowski sum, where the sum runs over the edges of $\G\setminus B$ with exactly one end in $S$.
If $S$ is connected in $\G\setminus B$, this is the inequality $B_\tau\ge0$ for the tube $\tau$ that contains every edge of $\G\setminus B$ between the vertices of $S$.
If $S$ is not connected, it is the sum of these inequalities over the connected components of $S$.
A tube that leaves out an edge $e$ of $\G\setminus B$ between two of its vertices has a propagator that is larger by $2Y_e$, and gives no new condition.

Second, we show that the Minkowski sum satisfies no further inequalities.
Such an inequality would bound a function $f_{\vec s}$ with general coefficients $s_v$ from below by its minimum.
If some $s_v$ is negative there is none, since on the cone the coordinate $x_v$ can be arbitrarily large and $f_{\vec s}$ is not bounded from below.
If no $s_v$ is negative, the minimum is
\begin{equation} \label{eq:support}
    h(\vec s){=}\vec s{\cdot}\vec p_B-\sum_{e=ab\notin B}Y_e\,|s_a{-}s_b|\,.
\end{equation}
Every such $\vec s$ is a positive combination of the indicator vectors of the nested sets $\{v:\ s_v\ge c\}$, and $h$ is additive on such a combination, since $|s_a-s_b|$ is.
Hence, the inequalities of the tubes imply $f_{\vec s}(\vec x)\ge h(\vec s)$ for every such $\vec s$, which proves that the two descriptions in~\eqref{eq:positiveCell} agree.

\paragraph{Faces.}
We find the faces of $\Qm_B$ from the Minkowski sum, and show that they are labelled by the extended minors, with the properties used in Sec.~\ref{sec:rule}.

A face of $\Qm_B$ is the set on which a function $f_{\vec s}$ with $s_v\ge0$ takes its minimum.  
Such a face of a Minkowski sum is the sum of the sets on which $f_{\vec s}$ is minimal on each summand.
The segment corresponding to an edge $e=ab$ of $\G\setminus B$ has the two end points $\pm Y_e(\vec e_b-\vec e_a)$, at which $f_{\vec s}$ takes the values $\pm Y_e(s_b-s_a)$.
If $s_a=s_b$, the function $f_{\vec s}$ is constant on the segment, and minimal on all of it.
If $s_a>s_b$, it is minimal only at the end point $Y_e(\vec e_b-\vec e_a)$, and if $s_a<s_b$ only at the other.
On the cone $\mathbb R^n_{\ge0}$, $f_{\vec s}$ is minimal on the cone spanned by the $\vec e_v$ with $s_v=0$.
Hence, the face does not depend on the values of the entries of $\vec s$, but only on how they compare: for every edge $e=ab$, whether $s_a=s_b$, $s_a>s_b$ or $s_a<s_b$, and for every vertex $v$, whether $s_v=0$ or $s_v>0$.

An extended minor records exactly these comparisons.
We set $s_0=0$, pinch every edge of $\hat\G\setminus B$ on which $\vec s$ takes the same value at both ends, and orient every other edge from the larger to the smaller value.
The edge between a vertex $v$ and $0$ is then pinched if $s_v=0$ and oriented into $0$ otherwise, and there is no directed cycle, since $\vec s$ decreases along the oriented edges.
The result is therefore an extended minor $\Fm$, and the sum of the sets on which $f_{\vec s}$ is minimal is
\begin{align} \label{eq:faceOfMinor}
    P_\Fm&{=}\vec p_B
    +\sum_{e:\,a\to b}Y_e\,(\vec e_b{-}\vec e_a)
    +\sum_{v\in W}\mathbb R_{\ge0}\,\vec e_v
    \nn\\&\quad
    +\sum_{e=ab\ \text{pinched}}Y_e\,[\vec e_a{-}\vec e_b,\,\vec e_b{-}\vec e_a]
    \,,
\end{align}
where the sums run over the oriented and the pinched edges of $\G$ in $\Fm$, and $W$ is the set of vertices of $\G$ in the region of $0$.
The four terms are the centre, the end point of the segment of every oriented edge, the half-lines of the vertices in the region of $0$, and the whole segment of every pinched edge.
Thus, every face of $\Qm_B$ is labelled by an extended minor.

Conversely, every extended minor, as defined in Sec.~\ref{sec:rule}, is the label of a face. 
To demonstrate this, we have to find a vector $\vec s$ such that its entries are equal on each region of the minor, decrease along every oriented edge, and vanish on the region of $0$.
Since there is no directed cycle, the regions of the minor can be numbered $0,1,2,\dots$ such that every oriented edge points from a region with a larger number to a region with a smaller one.
The region of $0$ can be given the number $0$, because no oriented edge leaves it.
We set $s_v$ to the number of the region of $v$.
Moreover, since $Y_e>0$, different extended minors have different faces~\eqref{eq:faceOfMinor}.
Thus, every extended minor corresponds to a face of $\Qm_B$ and the bijection between extended minors and faces is established.

The properties used in Sec.~\ref{sec:rule} can be read off from~\eqref{eq:faceOfMinor}.
Pinching an oriented edge replaces the end point of its segment by the whole segment, or adds a half-line if the edge ends at $0$.
Hence, $P_{\Fm'}\subseteq P_\Fm$ if and only if $\Fm$ is obtained from $\Fm'$ by pinching oriented edges, and the facets of $P_\Fm$, its maximal proper faces, are the $P_{\Fm'}$ of the splits $\Fm\lessdot\Fm'$.
On $P_\Fm$, the coordinates of every region $\rsf$ without $0$ sum to $-E_\rsf$, with the energy~\eqref{eq:regionEquations}.
These are the only conditions on the coordinates, so that the codimension of $P_\Fm$ is the number of regions without $0$.
Finally, $P_\Fm$ is unbounded exactly in the directions $\vec e_v$ of the vertices $v\in W$ in the region of $0$.
The bounded faces of $\Qm_B$ are therefore the extended minors in which $0$ is a region on its own, and they are the faces of $Z_B$.

\appsub{app:words}{Uniqueness of dS words and flags}

In the de Sitter symbol, each letter is the logarithm of a ratio of two energies, and expanding every ratio, $\slog{a/b}=\slog{a}-\slog{b}$, turns a flag into a sum of words with signs.
A word is a sequence of $n$ energies, in which the $k$th is the energy of one of the two parts of the $k$th split.
Here, we show that no word is produced by two different flags, of the same cell or of different cells.
Hence, no words cancel between flags, and every word of the de Sitter symbol has the coefficient $\pm1$.
The argument uses only the definitions of the extended minors, their splits and the energies~\eqref{eq:regionEquations}.

We regard the energies~\eqref{eq:regionEquations} as linear functions of independent variables $X_v$ and $Y_e$, so that $E_\rsf$ determines the set $\mathcal{V}_\rsf$.
Consider two flags with the same word.
We show first that they belong to the same cell, and then that they have the same splits.

\paragraph{The same cell.}
Suppose that an edge $e=ab$ is broken in one of them and not in the other, and consider the flag in which it is not broken.
If $a$ and $b$ leave the region of $0$ in the same split, the letter of this split is the energy of a region that contains both, in which $Y_e$ has the coefficient $0$, while in the other flag this coefficient is $2$.
If, say, $a$ leaves first, this split orients $e$ from $a$ to $b$, and $Y_e$ has the coefficient $-1$ in the letter of the split in which $b$ leaves, while in the other flag no energy contains a negative multiple of $Y_e$.
In both cases the two words differ, against the assumption.
Hence, the two flags belong to the same cell.

\paragraph{The same splits.}
Suppose now that they agree up to the minor $\Fm_{k-1}$.
The $k$th entry of the word is the energy of a set of vertices $\mathcal{V}_\rsf$, which lies in one region $\rsf'$ of $\Fm_{k-1}$, so that both flags divide $\rsf'$ into a part $\rsf$ with these vertices and its complement.
If $\rsf'$ is the region of $0$, then $\rsf$ is the tail in both.
Otherwise, the pinched edges between the two parts are oriented out of $\rsf$ if $\rsf$ is the tail and into $\rsf$ if it is the head. 
The two cases differ by the sign of $Y_e$ in $E_\rsf$.
Hence, the two flags have the same $k$th split and the same choice of numerator or denominator, and by induction they coincide.

\appsub{app:cone}{Derivation of $c_\g^\mathrm{lead}$}

Here, we derive the formula~\eqref{eqS:laplace} for the leading contour coefficients $c^{\rm lead}_\g$.
We first express the leading coefficient as an intersection pairing of two logarithmic forms, and then evaluate this pairing with Lam's flag formula~\cite{Lam:2024matroids}, which is a sum over flags of flats.
The evaluation has three steps.
First, we find the flags along which the form of the orthant has a residue: each corresponds to a cone in the variables $t_v=-\log x_v$, and its term in Lam's formula is the Laplace transform of this cone.
Second, we find which of these flags the basis form shares.
Third, we show that the cones of the shared flags fit together without overlap, and that the integral over their union reduces to the integral over the cone $K_\g$ of~\eqref{eqS:laplace}.

\paragraph{The pairing.}
The coefficients $c_\g$ of~\eqref{eqS:cPb} are the projections of the positive orthant $\gamma_\G$ onto the basis of cut contours,
\begin{equation} \label{eq:physExpansion}
    \gamma_\G
    {=} \sum_\g c_\g\,\gamma_\g
    \,.
\end{equation}
They are obtained from the intersection pairing of twisted homology.
The cut contours $\gamma_\g$ and their dual cycles $\check\gamma_\g$ are defined in~\cite{McLeod:2026kpo}.
The dual cycles are chosen such that the pairing is diagonal, ${}[\gamma_\h \vert \check\gamma_\g]=0$ for $\h\neq\g$ (App.~\ref{app:latticeProof}), so that pairing both sides of~\eqref{eq:physExpansion} with $\check\gamma_\g$ gives
\begin{equation} \label{eq:cRatio}
    c_\g{=}\frac{[\gamma_\G \vert \check\gamma_\g]}{[\gamma_\g \vert \check\gamma_\g]}
    {=}\frac{\la\check\vphi_\G \vert \vphi_\g\ra}{\la\check\vphi_\g \vert \vphi_\g\ra}\,\big(1{+}O(\alpha_v)\big)\,.
\end{equation}
To leading order in $\alpha_v$, a homology intersection number is the cohomology intersection number of the canonical forms of the two cycles~\cite{Mizera:2019gea, MatsubaraHeo:2021}.

The canonical form of a cut contour $\gamma_\g$ is the dual form $\check\vphi_\g$, and the canonical form of a dual cycle $\check\gamma_\g$ is the basis form $\vphi_\g$.
The canonical form of the orthant is
\begin{equation} \label{eq:orthantForm}
    \check\vphi_\G{=}\bigwedge_v\d\log\frac{x_v}{x_0}\,.
\end{equation}
The denominator is the diagonal entry $C_{\g\g}=\la\check\vphi_\g \vert \vphi_\g\ra$ of the intersection matrix~\eqref{eqS:coaction}, so that
\begin{align} \label{eq:pairingLam}
    c^{\rm lead}_\g\,C_{\g\g}{=}\la\check\vphi_\G \vert \vphi_\g\ra\,.
\end{align}
Since $C_{\g\g}$ is given in~\eqref{eqS:coaction}, only the pairing on the right-hand side of~\eqref{eq:pairingLam} remains to be computed.

\paragraph{Lam's flag formula.}
To compute~\eqref{eq:pairingLam}, we use Lam's flag formula for the cohomology intersection number~\cite{Lam:2024matroids}.
We work in $\mathbb P^n$ with homogeneous coordinates $(x_0:x_1:\cdots:x_n)$, the hyperplane at infinity $H_0=\{x_0=0\}$, the coordinate hyperplanes $H_v=\{x_v=0\}$ and the propagators $B_\tau=\sum_{v\in\V_\tau}x_v+B_\tau(0)\,x_0$ for all tubes $\tau$ of $\G$, where $B_\tau(0)\neq0$ is the value of the propagator~\eqref{eq:singular_divisors} at $\vec x=0$.
The twist $u_\G=\prod_v(x_v/x_0)^{\alpha_v}$ gives the hyperplane $H_v$ the exponent $\alpha_v$ and $H_0$ minus the sum of these exponents, while the propagators have none.
As in~\cite{Lam:2024matroids}, a flat is a closed set of hyperplanes.
The closure $\mathrm{cl}(S)$ of a set $S$ of hyperplanes consists of all hyperplanes of the arrangement that contain the intersection of the hyperplanes in $S$, and $F$ is a flat if $\mathrm{cl}(F)=F$.
We write $a_F$ for the sum of the exponents of the hyperplanes in $F$.
A complete flag is a chain of flats
\begin{equation} \label{eq:completeFlag}
    \varnothing{=}F_0\subset F_1\subset\cdots\subset F_n\subset F_{n+1}{=}\hat 1\,,
\end{equation}
in which $F_k$ has rank $k$, that is, its hyperplanes intersect in codimension $k$.
Every flag starts at the empty set and ends at the set $\hat 1$ of all hyperplanes.
The hyperplanes of $\hat 1$ have no common point in $\mathbb P^n$, so that $\hat 1$ does not appear in the geometry: it is extra data that belongs to the matroid of the arrangement.
Its exponent is the sum of all exponents, which is zero, and it does not enter the formula.

Lam's flag formula~\cite{Lam:2024matroids} gives the pairing of two logarithmic $n$-forms as a sum over the complete flags of flats, provided that the exponents are generic: $a_F$ is not an integer for any flat $F$ that enters.
Here the propagators have no exponent, so that this condition fails for the flats generated by propagators alone.
The formula nevertheless holds for the pairing~\eqref{eq:pairingLam}, since the form of the orthant has no residue along such flats, as we explain below.
We only need it for the pairing~\eqref{eq:pairingLam} with the form of the orthant,
\begin{align} \label{eq:lamFlags}
    \la\check\vphi_\G \vert \vphi_\g\ra=\sum_{F_1\subset\cdots\subset F_n}\frac{\mathrm{Res}_{F_\bullet}(\check\vphi_\G)\,\mathrm{Res}_{F_\bullet}(\vphi_\g)}{a_{F_1}\cdots a_{F_n}}\,,
\end{align}
where $\mathrm{Res}_{F_\bullet}$ is the iterated residue along the flag.

These flags of flats are not the flags of faces of $\Qm_B$ of Sec.~\ref{sec:rule}.
They are flags of flats of the full arrangement, which contains both the twisted hyperplanes $H_0,\dots,H_n$ and the untwisted propagators.
The form of the orthant $\check\vphi_\G$ has a non-zero residue only along the flags whose flats are closures of subsets of $\{H_0,\dots,H_n\}$.
These hyperplanes are generically twisted.
However, some propagators meet their intersections in a non-normal-crossing position, so that we have to check that the exceptional divisors of these flats are also generically twisted.
The exponent of the exceptional divisor of $F$ is $a_F$, which for these flats is a non-zero sum of the $\alpha_v$.
Hence, every flat that enters the sum is generically twisted, and Lam's formula applies to this pairing verbatim.

\paragraph{Dual forms on cuts.}
For a dual form supported on a cut, as in the intersection numbers $C_{\g\h}$ of the basis, Lam's formula has to be modified.
The propagators are then boundary divisors on the dual side and polar divisors on the other, without exponent on either, and the pairing is taken on the cut, after the residues at its propagators.
How to compute such intersection numbers is demonstrated in~\cite{Caron-Huot:2021xqj, Caron-Huot:2021iev, De:2024zic}.
For the diagonal entries, the residue of $\vphi_\g$ on the cut of $\g$ is $|\Csf_\g|$ times the canonical form of the product of simplices $\Delta_\g$, and each simplex contributes $\sum_{w\in\V_\rsf}\prod_{v\in\V_\rsf\setminus\{w\}}1/\alpha_v=\alpha_\rsf/\prod_{v\in\V_\rsf}\alpha_v$, which reproduces~\eqref{eqS:coaction}.

\paragraph{Flags of the orthant.}
Since~\eqref{eq:lamFlags} is a sum of products of two residues, only the flags along which both forms have a residue contribute.
We start by analyzing the canonical form of the orthant which has a non-zero residue only along the flags whose flats are closures of subsets of $\{H_0,H_1,\dots,H_n\}$.
Such a flag is given by an ordering $(i_1,\dots,i_{n+1})$ of the elements of $\V_\G\cup\{0\}$, through
\begin{equation} \label{eq:ordering}
    F_k{=}\mathrm{cl}(H_{i_1},\dots,H_{i_k})\,,
    \qquad k=1,\dots,n\,.
\end{equation}
The last element $i_{n+1}$ generates no flat.
As long as $0$ is not among $i_1,\dots,i_k$, the closure adds nothing.
Once it is, the closure also contains the propagator $B_\tau$ of every tube whose vertices are all among $i_1,\dots,i_k$, since at $x_0=0$ a propagator reduces to $\sum_{v\in\V_\tau}x_v$.
The propagators have no exponent, so that, with $\alpha_0=-\sum_v\alpha_v$ for the exponent of $H_0$,
\begin{align} \label{eq:aF}
    a_{F_k}{=}\alpha_{i_1}{+}\cdots{+}\alpha_{i_k}\,.
\end{align}

The formula~\eqref{eqS:laplace} for $c^{\rm lead}_\g$ is an integral over the cone $K_\g$ defined below it, while~\eqref{eq:lamFlags} is a sum of rational terms.
To connect the two, we write each term of~\eqref{eq:lamFlags} as an integral.
In the variables $t_v=-\log x_v$, with $t_0=0$, the twist is $u_\G=e^{-\sum_v\alpha_vt_v}$.
To a flag $F_\bullet$ we assign the cone $K_{F_\bullet}$ of the $\vec t$ with $t_{i_1}\ge t_{i_2}\ge\cdots\ge t_{i_{n+1}}$: this is the region in which the flats of the flag are approached in order.
In terms of the differences $\delta_k=t_{i_k}-t_{i_{k+1}}\ge0$, the exponent of the twist is $\sum_v\alpha_vt_v=\sum_{k=1}^na_{F_k}\delta_k$, since the exponent of $\hat 1$ is zero.
The cone is the set where all these differences are non-negative, so that the integral of the twist over it factorises into one integral for each flat of the flag,
\begin{equation} \label{eq:coneIntegral}
    \int_{K_{F_\bullet}}\!\!\!e^{-\sum_v\alpha_vt_v}\d^n\vec t{=}\prod_{k=1}^{n}\int_0^\infty\!\!\!e^{-a_{F_k}\delta_k}\d\delta_k{=}\prod_{k=1}^{n}\frac{1}{a_{F_k}}\,,
\end{equation}
which is the factor of the flag in~\eqref{eq:lamFlags}.
It is understood by analytic continuation in the $\alpha_v$, and it is the Laplace transform of the cone.

A generic $\vec t\in\mathbb R^n$ lies in the cone $K_{F_\bullet}$ of exactly one flag: the one whose ordering lists the elements of $\V_\G\cup\{0\}$ in decreasing order of $\vec t$.
Thus, the cones $K_{F_\bullet}$ tile $\mathbb R^n$ without overlap, and Lam's formula~\eqref{eq:lamFlags} becomes
\begin{equation} \label{eq:lamCones}
    \la\check\vphi_\G \vert \vphi_\g\ra
    {=}\sum_{F_\bullet}\mathrm{Res}_{F_\bullet}(\check\vphi_\G)\,\mathrm{Res}_{F_\bullet}(\vphi_\g) \!\int_{K_{F_\bullet}}\!\!\!u_\G\,\d^n\vec t\,.
\end{equation}
Here, the sum runs over the flags of the orthant, that is, over the orderings of $\V_\G\cup\{0\}$.
Along each of them the residue of $\check\vphi_\G$ is $\pm1$, while the residue of $\vphi_\g$ vanishes along many of them.
Thus,~\eqref{eq:lamCones} is an integral of the twist over the union of the cones of those orderings along which $\vphi_\g$ has a non-zero residue, with a sign given by the product of the two residues.
In the next two paragraphs we find these orderings, show that the product of the residues is $+1$ along each of them, and show that the union of their cones reduces to the cone $K_\g$ of~\eqref{eqS:laplace}.

\paragraph{Flags shared with the basis form.}
To determine the subset of flags shared with the form of the orthant, we need an explicit formula for the basis form $\vphi_\g$.
It is a sum over the cut tubings $\csf\in\Csf_\g$ and over the tuples $\vec w=(w_{\rsf_1},\dots,w_{\rsf_{|\Rsf_\g|}})\in\bigtimes_{\rsf\in\Rsf_\g}\V_\rsf$ with one vertex $w_\rsf$ from every region~\cite{Glew:2025ypb},
\begin{equation} \label{eq:phiVertexOrder}
    \vphi_\g{=}\sum_{\csf\in\Csf_\g}\sum_{\vec w}\vphi_\g^{\csf,\vec w}\,,
\end{equation}
with the terms
\begin{equation} \label{eq:phiTerm}
    \vphi_\g^{\csf,\vec w}{=}\bigwedge_{v}\ \d\log
    \begin{cases}
        B_{\tau^\csf_v}/x_0 & \text{if } v\in\vec w\,,\\
        x_v/x_0 & \text{if } v\notin\vec w\,,
    \end{cases}
\end{equation}
where the wedge product is in the order of the vertices, $v\in\vec w$ means that $v$ is one of the entries of $\vec w$, and $\tau^\csf_v$ is the smallest tube of $\csf$ that contains the vertex $v$.

The term $\vphi_\g^{\csf,\vec w}$ differs from the canonical form of the orthant~\eqref{eq:orthantForm} in one factor for every region: for every $v\in\vec w$, the coordinate $x_v$ is replaced by the propagator $B_{\tau^\csf_v}$.
On the affine chart, no propagator vanishes on the flats of these flags, but at $x_0=0$ a propagator reduces to the sum of the coordinates of its tube.
Once all vertices of the tube but $v$ have been set to zero, it is the coordinate $x_v$ itself, and its factor has the same residue as the factor it replaced.
Recall that a flag of the orthant is given by an ordering of $\V_\G\cup\{0\}$~\eqref{eq:ordering}.
Writing $a\prec b$ when $a$ comes before $b$ in this ordering, we therefore have
\begin{equation} \label{eq:sharedCondition}
    \mathrm{Res}_{F_\bullet}\vphi_\g^{\csf,\vec w}{\neq}0
    \ \Leftrightarrow\ 
    \{0\}\cup\V_{\tau^\csf_v}{\setminus}\{v\}\prec v\  \forall\ v \in \vec w\,,
\end{equation}
that is, every vertex in $\vec w$ comes after $0$ and after all other vertices of its tube.
In particular, every region has a vertex that comes after $0$.

Each flag in~\eqref{eq:lamCones} is compatible with at most one term $\vphi_\g^{\csf,\vec w}$ of~\eqref{eq:phiVertexOrder}, that is, at most one term has a non-zero residue along it.
The compatible term is the one in which every entry of $\vec w$ comes after $0$ and after all other vertices of its region: $0\prec w_\rsf$ and $v\prec w_\rsf$ for all $v\in\V_\rsf\setminus\{w_\rsf\}$.
Once $\vec w$ is fixed, the flag is compatible with only one cut tubing, by~\eqref{eq:sharedCondition}.
The compatible term has the same residue along the flag as the form of the orthant,
\begin{equation} \label{eq:equalResidues}
    \mathrm{Res}_{F_\bullet}\vphi_\g^{\csf,\vec w}{=}\mathrm{Res}_{F_\bullet}\check\vphi_\G{=}\pm1\,.
\end{equation}
Indeed, both forms have their factors in the order of the vertices, and each factor is used at the same step of the flag, with $B_{\tau^\csf_v}$ in the place of $x_v$ for every $v\in\vec w$.
Since this term enters~\eqref{eq:phiVertexOrder} with the coefficient one, the product of the two residues in~\eqref{eq:lamCones} is $+1$ along every such flag.

\paragraph{The union of the cones.}
It remains to find the union of the cones $K_{F_\bullet}$ of the compatible flags and to integrate over it.
By~\eqref{eq:pairingLam},~\eqref{eq:lamCones} and~\eqref{eq:equalResidues},
\begin{equation} \label{eq:unionIntegral}
    c^{\rm lead}_\g\,C_{\g\g}{=}\sum_{F_\bullet\ \text{compatible}}\ \int_{K_{F_\bullet}}\!\!\!u_\G\,\d^n\vec t\,,
\end{equation}
where a flag is compatible if some term of~\eqref{eq:phiVertexOrder} has a non-zero residue along it.

We first translate the condition~\eqref{eq:sharedCondition} into the variables $\vec t$.
A generic $\vec t$ lies in the cone of the flag whose ordering lists the elements of $\V_\G\cup\{0\}$ in decreasing order of $t$, with $t_0=0$, so that $a\prec b$ means $t_a>t_b$.
The entry $w_\rsf$ of $\vec w$ is the last vertex of its region, and hence the vertex of the region at which $t$ is smallest.
We write
\begin{equation} \label{eq:minimum}
    m_\rsf(\vec t){=}\min_{v\in\V_\rsf}t_v
\end{equation}
for this smallest value.
In these terms, the condition~\eqref{eq:sharedCondition} for a given cut tubing $\csf$ consists of two sets of inequalities.
First, $m_\rsf(\vec t)<0$ for every region $\rsf$, since $w_\rsf$ comes after $0$.
Second, $m_\rsf(\vec t)<m_{\rsf'}(\vec t)$ for every other region $\rsf'$ inside the tube $\tau^\csf_{w_\rsf}$, since $w_\rsf$ comes after all other vertices of this tube.

The first set does not involve $\csf$.
The second does, but a cut tubing that satisfies it exists if and only if
\begin{equation} \label{eq:edgeInequalities}
    m_{\rsf'}(\vec t) < m_\rsf(\vec t)
    \ \ \text{for every oriented edge }\rsf{\to}\rsf'\,.
\end{equation}
Indeed, a tube may cross an oriented edge only where the arrow points out of it.
Hence, for an edge oriented from $\rsf$ to $\rsf'$, the tube $\tau^\csf_{w_{\rsf'}}$ contains $\rsf$, and the second set of inequalities gives~\eqref{eq:edgeInequalities}.
Conversely, if~\eqref{eq:edgeInequalities} holds, we define a cut tubing $\csf$ by taking as $\tau^\csf_{w_\rsf}$ the connected component of $\rsf$ in the part of the graph formed by the regions $\rsf'$ with $m_{\rsf'}(\vec t)\ge m_\rsf(\vec t)$.
Every edge that leaves this tube ends on a region with a smaller minimum, so that by~\eqref{eq:edgeInequalities} its arrow points out of the tube, and these tubes form a cut tubing.

Thus, up to sets of measure zero, the cones of the compatible flags tile the set of $\vec t\in\mathbb R^n$ with $m_\rsf(\vec t)<0$ for every region and with~\eqref{eq:edgeInequalities}.
Comparing with the definition of $K_\g$ below~\eqref{eqS:laplace}, these are the $\vec t$ whose minima $m_\rsf(\vec t)$ form a point in the interior of $-K_\g$.

\paragraph{The integral over the union.}
Since the cones do not overlap,~\eqref{eq:unionIntegral} is the integral of the twist over this set, understood as the sum of the Laplace transforms of the cones.
The conditions that define the set involve only the minima.
We therefore change variables in every region to the minimum and the distances from it: $\rho_v=t_v-m_\rsf$ for $v\in\V_\rsf$.
These are non-negative, and $\rho_v=0$ at the vertex where the minimum is attained.
With $\alpha_\rsf=\sum_{v\in\V_\rsf}\alpha_v$, the exponent of the twist becomes
\begin{equation} \label{eq:exponentSplit}
    \sum_v\alpha_vt_v{=}\sum_{\rsf}\alpha_\rsf m_\rsf+\sum_v\alpha_v\rho_v\,.
\end{equation}

We split the set according to the vertex $w_\rsf$ at which the minimum of each region is attained, that is, according to the tuple $\vec w$.
For a given $\vec w$, the distances $\rho_v$ with $v\notin\vec w$ run independently from zero to infinity, and the integral factorises,
\begin{equation} \label{eq:factorised}
    c^{\rm lead}_\g C_{\g\g}
    {=}\!\sum_{\vec w}\!
    \int_{-K_\g}
        \!\!\!\!\!\!\!
        \d\vec m\  
        e^{-\sum_\rsf\!\alpha_\rsf m_\rsf} 
    \prod_{v\notin\vec w}
    \int_0^\infty
        \!\!\!\!\!
        \d\rho_v\
        e^{-\alpha_v\rho_v} 
    .
\end{equation}
Each integral over a $\rho_v$ gives $1/\alpha_v$, and the sum over $\vec w$ is a product over the regions,
\begin{equation} \label{eq:regionFactor}
    \sum_{\vec w}\prod_{v\notin\vec w}\frac{1}{\alpha_v}{=}\prod_{\rsf}\sum_{w\in\V_\rsf}\prod_{v\in\V_\rsf\setminus\{w\}}\!\frac{1}{\alpha_v}{=}\prod_{\rsf}\frac{\alpha_\rsf}{\prod_{v\in\V_\rsf}\alpha_v}\,,
\end{equation}
which is $C_{\g\g}/|\Csf_\g|$ by~\eqref{eqS:coaction}.

The integral over the minima runs over $-K_\g$.
Substituting $m_\rsf=-t_\rsf$ turns it into the integral of $e^{+\sum_\rsf\alpha_\rsf t_\rsf}$ over $K_\g$.
This is $(-1)^{|\Rsf_\g|}$ times the integral in~\eqref{eqS:laplace}, since the Laplace transform of a cone of dimension $|\Rsf_\g|$ is homogeneous of degree $-|\Rsf_\g|$ in the exponents.
Altogether,
\begin{equation} \label{eq:coneResult}
    c^{\rm lead}_\g\,C_{\g\g}{=}\frac{C_{\g\g}}{|\Csf_\g|}\,(-1)^{|\Rsf_\g|}\!\!\int_{K_\g}\!\!\!e^{-\sum_\rsf\alpha_\rsf t_\rsf}\d^{|\Rsf_\g|}\vec t\,,
\end{equation}
which is~\eqref{eqS:laplace}.

\appsub{app:latticeProof}{The full contour coefficients $c_\g$}

In this section, we prove~\eqref{eqS:lattice} for generic exponents and energies.
In~\eqref{eqS:lattice}, $u_\G$ is continued to $\gamma_\g$ through $\mathrm{Im}\,x_v>0$, and $\gamma_\g$ passes every propagator on the side $\mathrm{Im}\,B_\tau>0$.
We construct a twisted cycle dual to each cut contour, evaluate its intersection numbers with the cut contour and with the physical contour, and show that these intersection numbers determine the expansion~\eqref{eq:physExpansion}.

\paragraph{The dual cycles.}
Consider the chambers of the real arrangement of the hyperplanes $H_v$ and the propagators.
For a bounded face $\g$, let $\check\gamma_\g$ be the union of the chambers on which the propagators that $\g$ puts on shell are negative and the coordinates $x_v$ of the vertices of each region in $\Rsf_\g$ have a common sign.
Its boundary lies only on these propagators, and we take it with the loading $u_\G^{-1}$, continued through $\mathrm{Im}\,x_v>0$, so that it has intersection numbers with the cut contours and with $\gamma_\G$.
We regularize $\gamma_\G$ on the wonderful compactification obtained by blowing up the flats of $H_0,\dots,H_n$~\cite{Lam:2024matroids}.
Up to the sign $(-1)^n$, $\vphi_\g$ is the canonical form of $\check\gamma_\g$, since the cut tubings of $\g$ triangulate $\check\gamma_\g$ near $\Delta_\g$.

If ${}[\gamma_\h \vert \check\gamma_\g]=0$ for every $\h\neq\g$, the intersection number of~\eqref{eq:physExpansion} with $\check\gamma_\g$ gives the first equality in~\eqref{eq:cRatio}.
We prove this orthogonality below, and show that
\begin{align} \label{eq:dualPairings}
    {}[\gamma_\g \vert \check\gamma_\g]&{=}\frac{(-1)^n\,|\Csf_\g|\,e^{i\pi\sum_v\alpha_v}}{(2\pi i)^{|\Rsf_\g|}}\prod_{\rsf\in\Rsf_\g}\frac{1-e^{-2\pi i\alpha_\rsf}}{\prod_{v\in\V_\rsf}(1-e^{-2\pi i\alpha_v})}\,,
    \nn\\
    {}[\gamma_\G \vert \check\gamma_\g]&{=}(-1)^{n-|\Rsf_\g|}\,e^{i\pi\sum_v\alpha_v}\prod_{\rsf\in\Rsf_\g}\frac{1-e^{-2\pi i\alpha_\rsf}}{\prod_{v\in\V_\rsf}(1-e^{-2\pi i\alpha_v})}
    \nn\\&\qquad\times\sum_{\vec t\in K_\g\cap\mathbb Z^{|\Rsf_\g|}_{\ge1}}e^{-2\pi i\sum_\rsf\alpha_\rsf t_\rsf}\,,
\end{align}
whose ratio is~\eqref{eqS:lattice}.

\paragraph{Orthogonality.}
Since $\gamma_\h$ takes the residues at the propagators of the cut tubing of $\h$, ${}[\gamma_\h \vert \check\gamma_\g]$ reduces to the intersection number of $\Delta_\h$ with the face of $\check\gamma_\g$ on the cut of $\h$.
This face has full dimension only if the propagators that $\g$ and $\h$ both put on shell cut out the cut of $\h$.
Then every region of $\h$ is a union of regions of $\g$, every edge that $\h$ orients is oriented in the same direction in $\g$, and every edge that $\h$ breaks is broken in $\g$, so that $\h$ is obtained from $\g$ by pinching oriented edges.
For every other $\h$, the face has lower dimension and the intersection number vanishes.

For $\h\neq\g$ obtained from $\g$ by pinching oriented edges, the face is bounded by propagators that $\g$ puts on shell and that cross $\Delta_\h$.
Since $\Delta_\h$ passes each of them on the side $\mathrm{Im}\,B_\tau>0$, $\Delta_\h$ and the face can be displaced in imaginary directions until they are disjoint, and the intersection number vanishes.

\paragraph{The intersection number with the cut contour.}
Near $\Delta_\g$, $\check\gamma_\g$ is a cone times $\Delta_\g$, and $\gamma_\g$ is the torus of the residues at the propagators of the cut tubing of $\g$ times the regularization of $\Delta_\g$.
The intersection number factorizes into the intersection number of the cone with the torus and that of $\Delta_\g$ with its regularization, and the branches of $u_\G$ and $u_\G^{-1}$ give the phase $e^{i\pi\sum_v\alpha_v}$.
The first factor is $(2\pi i)^{-|\Rsf_\g|}$ times the integral of the canonical form of the cone over the torus.
Since $\gamma_\g$ takes the residues, and the residue of $\vphi_\g$ is $|\Csf_\g|$ times the canonical form of $\Delta_\g$, this integral is $(-1)^n|\Csf_\g|$.
The second factor is the product over the simplices of $\Delta_\g$ of their intersection numbers with their regularizations, which are the factors of the regions in~\eqref{eq:dualPairings}~\cite[Thm.~12.9]{Lam:2024matroids}.

\paragraph{The intersection number with the physical contour.}
On the wonderful compactification, the regularization of $\gamma_\G$ replaces a neighbourhood of the boundary of the orthant by tori.
A chamber of $\check\gamma_\g$ meets it in points labelled by flags of flats of $H_0,\dots,H_n$ together with signs.
Each point contributes the product of $1/(e^{2\pi i a_F}-1)$ over the flats $F$ of its flag, times a phase $e^{i\pi a_F}$ and a sign for every flat $F$ across which the sign changes.
This has the form of Lam's formula for the Betti homology intersection form~\cite[Prop.~14.1]{Lam:2024matroids}, which assumes exponents on all hyperplanes, and the same computation holds here, where the propagators carry no exponent.

Expanding each factor in a geometric series labels the terms by half-integer vectors $y\in(\tfrac12\mathbb Z)^n$ with the weights $e^{-2\pi i\sum_v\alpha_vy_v}$: the level sets of $y$ give the flag, and the half-integer coordinates of $y$ give the signs.
Such a term belongs to $\check\gamma_\g$ if the coordinates of $y$ on each region are all integers or all half-integers, and the minimum of $y$ on every tube that $\g$ puts on shell is negative and attained at a half-integer.
With the integers $k_\rsf$ fixed by the minima of $y$ on the regions, the sum over the sets of regions that carry half-integers is an inclusion--exclusion that vanishes unless $k_\rsf\le0$ for every region and $k_{\rsf'}<k_\rsf$ for every oriented edge from $\rsf$ to $\rsf'$.
Stanley's reciprocity for $P$-partitions~\cite{Stanley:1972} turns this strict sum into the sum over $K_\g\cap\mathbb Z^{|\Rsf_\g|}_{\ge1}$, and the offsets of $y$ from the minima give the factors of the regions.

\paragraph{Completeness.}
From three vertices on, the cut contours do not span the twisted homology, so that the steps above only show that $\gamma_\G-\sum_\g c_\g\gamma_\g$ has zero intersection number with every $\check\gamma_\g$.
The twisted homology is spanned by the cycles that take the residues along a flag of flats of the propagators and then integrate over the regularization of a bounded chamber of the hyperplanes $H_v$ in the last flat, by induction on the number of propagators starting from Kohno's theorem~\cite{Kohno:1986} (see~\cite[Thm.~12.3]{Lam:2024matroids}).
On such a cycle, the periods of every $\vphi_\h$ and the intersection numbers with every $\check\gamma_\g$ are given by the same residues.
Both vanish unless the last flat is the cut of a bounded face, and then both are the same multiple of those on its cut contour.
Thus, on every cycle, the periods of the $\vphi_\h$ are the same linear combinations of the intersection numbers with the $\check\gamma_\g$ as on the cut contours.
Hence $\gamma_\G-\sum_\g c_\g\gamma_\g$ has zero period on every $\vphi_\h$, which is~\eqref{eq:physExpansion} with the coefficients~\eqref{eqS:lattice}.

The proof uses the graph only through the order of the regions given by the oriented edges and through the propagators, so that it applies to loops without change.
We have checked~\eqref{eqS:lattice} numerically against the integral over $x_v\ge0$ on the chains with two to four sites, the four-site star, the bubble, the triangle, the triangle with a doubled edge and the triangle with a tail.

\paragraph{The geometric series of the splits.}
The simplicial cones into which $K_\g$ is divided by the order of its variables (App.~\ref{app:reorganized}) divide its lattice points in the same way.
We number the regions of $\g$ such that every oriented edge points from a smaller to a larger number, and assign a lattice point with equal $t_\rsf$ to the simplicial cone in which these numbers increase~\cite{Stanley:1972}.
In a simplicial cone, the differences between consecutive $t_\rsf$, in the order in which the descent divides off the regions, are independent integers: positive at the first split and at every split that divides off a region with a smaller number than the split before it, and non-negative otherwise.
Since $\sum_\rsf\alpha_\rsf t_\rsf$ is the sum over the splits of $\alpha_{W_{\Fm_{i-1}}}$ times the $i$th difference, the $i$th split contributes the geometric series
\begin{equation} \label{eq:exactSplit}
    \frac{-2\pi i}{e^{2\pi i\alpha_{W_{\Fm_{i-1}}}}-1}
    \quad\text{or}\quad
    \frac{-2\pi i\,e^{2\pi i\alpha_{W_{\Fm_{i-1}}}}}{e^{2\pi i\alpha_{W_{\Fm_{i-1}}}}-1}
\end{equation}
instead of $-1/\alpha_{W_{\Fm_{i-1}}}$, the first for a positive and the second for a non-negative difference, and the sum over descents~\eqref{eqS:xi} gives the full coefficient~\eqref{eqS:lattice}.

\paragraph{The leading term and the two-site chain.}
As $\alpha_v\to0$, each factor~\eqref{eq:exactSplit} is $-1/\alpha_{W_{\Fm_{i-1}}}$ times a power series in $\alpha_{W_{\Fm_{i-1}}}$ whose coefficients are rational multiples of powers of $i\pi$, so that~\eqref{eqS:lattice} reduces to~\eqref{eqS:laplace} and every correction is proportional to a power of $i\pi$.
For the two-site chain,
\begin{align} \label{eq:latticeTwoSite}
    c_{\exttwo[.45]{p}{r}{r}}&{=}\frac{-2\pi i}{e^{2\pi i\alpha_{12}}-1}\,,
    \qquad
    c_{\exttwo[.45]{b}{r}{r}}{=}\frac{2\pi i}{e^{2\pi i\alpha_1}-1}\,\frac{2\pi i}{e^{2\pi i\alpha_2}-1}\,,
    \nn\\
    c_{\exttwo[.45]{r}{r}{r}}&{=}\frac{2\pi i}{e^{2\pi i\alpha_{12}}-1}\,\frac{2\pi i\,e^{2\pi i\alpha_2}}{e^{2\pi i\alpha_2}-1}\,,
\end{align}
with $\alpha_{12}=\alpha_1+\alpha_2$, which reduce to $-1/\alpha_{12}$, $1/(\alpha_1\alpha_2)$ and $1/(\alpha_2\alpha_{12})$.
For $\exttwo[.6]{r}{r}{r}$, the single descent divides off $\{1\}$ and then $\{2\}$, and the product of its two contributions is the coefficient in~\eqref{eq:latticeTwoSite}.

\appsub{app:walksToFlags}{Exchange of letters and descents}

Appendix~\ref{app:reorganized} turns the sum over walks~\eqref{eqS:walks} into the flag rule in two steps.
The exchange relation~\eqref{eqS:exchange} moves the vectors $\vec\xi_\Fm$ through the matrix $\mathbf M$, and the replacement~\eqref{eqS:contraction} keeps only the walks that end on a vertex.
Here, we prove both.
First, we write the entries of the vectors $\vec\xi_\Fm$ as integrals over cones.
Second, we prove the exchange relation: it is the divergence theorem on these cones, whose facets are the splits.
Third, we evaluate the contraction $\vec\xi_{\Fm_m}\cdot\mathbf C\cdot\vec b$ at the end of a walk in~\eqref{eqS:chains}.
Fourth, we show that the only walks that survive are those that end on a vertex: all others cancel between different cells.

\paragraph{The entries of the vectors $\vec \xi_\Fm$.}
Recall that, for an extended minor $\Fm$, the row vector $\vec\xi_\Fm$ has one entry $\xi_\Fm(\f)$ for every bounded face $\f$: the sum~\eqref{eqS:xi} over the descents from $\Fm$ to $\f$.
We first determine the bounded faces on which a descent from $\Fm$ can end.

Throughout, $\Fm$ has the broken set $B$, and $W=W_\Fm=\V_{\rsf_0(\Fm)}\setminus\{0\}$ is the set of vertices of $\G$ in $\rsf_0(\Fm)$.
Every split of a descent divides $\rsf_0$: its tail is a set of vertices of $W$, which leaves $\rsf_0$ and becomes a region of its own.
The other regions of $\Fm$ are never touched.
A descent from $\Fm$ therefore ends on a bounded face $\f$ that agrees with $\Fm$ outside $W$ and divides $W$ into regions.
We call a bounded face $\f$ \emph{reachable} from $\Fm$ if a descent from $\Fm$ ends on $\f$.
The reachable faces are exactly the bounded faces of this form: $\Fm$ is obtained from each of them by pinching every edge of $\hat\G\setminus B$ between two vertices of $W\cup\{0\}$.
For example, consider the extended minor
\begin{equation} \label{eq:compatibleExample}
    \Fm = \extgraphCB[.6]{\fill[gray!30,rounded corners=3pt] (.74,-.36) rectangle (2.56,.36); \node[gray!70!black,font=\scriptsize] at (1.65,-.8) {\ensuremath{W}};}{1/0/0/black,2/1.1/0/splitColor,3/2.2/0/splitColor,0/1.1/.8/splitColor}{1/2/r/black,2/3/p/splitColor,1/0/r/black,2/0/p/splitColor,3/0/p/splitColor}
\end{equation}
of the three-site chain. 
It has $\rsf_0$ drawn in \textcolor{splitColor}{violet} and $W=\{2,3\}$ marked in \textcolor{gray}{grey}.
One of its descents is
\begin{equation} \label{eq:descentExample}
    \extgraphC[.6]{1/0/0/black,2/1.1/0/splitColor,3/2.2/0/splitColor,0/1.1/.8/splitColor}{1/2/r/black,2/3/p/splitColor,1/0/r/black,2/0/p/splitColor,3/0/p/splitColor}
    \lessdot
    \extgraphC[.6]{1/0/0/black,2/1.1/0/tailColor,3/2.2/0/splitColor,0/1.1/.8/splitColor}{1/2/r/black,2/3/r/black,1/0/r/black,2/0/r/black,3/0/p/splitColor}
    \lessdot
    \extgraphC[.6]{1/0/0/black,2/1.1/0/black,3/2.2/0/tailColor,0/1.1/.8/splitColor}{1/2/r/black,2/3/r/black,1/0/r/black,2/0/r/black,3/0/r/black}\,,
\end{equation}
where the tail of each split is drawn in \textcolor{tailColor}{magenta}: it takes the vertex $2$ out of $W$, and then the vertex $3$.
The vertex $1$ and its edges are never touched.
The other two descents of $\Fm$ are
\begin{equation} \label{eq:descentExampleOne}
    \extgraphC[.6]{1/0/0/black,2/1.1/0/splitColor,3/2.2/0/splitColor,0/1.1/.8/splitColor}{1/2/r/black,2/3/p/splitColor,1/0/r/black,2/0/p/splitColor,3/0/p/splitColor}
    \lessdot
    \extgraphC[.6]{1/0/0/black,2/1.1/0/tailColor,3/2.2/0/tailColor,0/1.1/.8/splitColor}{1/2/r/black,2/3/p/tailColor,1/0/r/black,2/0/r/black,3/0/r/black}\,,
\end{equation}
in which $W$ remains one region, and
\begin{equation} \label{eq:descentExampleTwo}
    \extgraphC[.6]{1/0/0/black,2/1.1/0/splitColor,3/2.2/0/splitColor,0/1.1/.8/splitColor}{1/2/r/black,2/3/p/splitColor,1/0/r/black,2/0/p/splitColor,3/0/p/splitColor}
    \lessdot
    \extgraphC[.6]{1/0/0/black,2/1.1/0/splitColor,3/2.2/0/tailColor,0/1.1/.8/splitColor}{1/2/r/black,2/3/l/black,1/0/r/black,2/0/p/splitColor,3/0/r/black}
    \lessdot
    \extgraphC[.6]{1/0/0/black,2/1.1/0/tailColor,3/2.2/0/black,0/1.1/.8/splitColor}{1/2/r/black,2/3/l/black,1/0/r/black,2/0/r/black,3/0/r/black}\,,
\end{equation}
in which the vertex $3$ is taken out first.

The last faces of~\eqref{eq:descentExample}, \eqref{eq:descentExampleOne} and~\eqref{eq:descentExampleTwo} are the three faces reachable from $\Fm$.
We write $\Rsf^W_\f$ for the set of regions of $\f$ inside $W$, and $k=|\Rsf^W_\f|$ for their number.
In the example, $k=1$ for the last face of~\eqref{eq:descentExampleOne}, and $k=2$ for the last faces of~\eqref{eq:descentExample} and~\eqref{eq:descentExampleTwo}.

A descent from $\Fm$ to a reachable face $\f$ takes the regions of $\Rsf^W_\f$ out of $W$ one at a time, in some order $\rsf_1,\dots,\rsf_k$.
The split that takes out $\rsf_i$ orients the edges between $\rsf_i$ and the regions that are still in $W$ out of $\rsf_i$.
Hence, an order belongs to a descent exactly if every oriented edge of $\f$ between two regions of $\Rsf^W_\f$ points from the earlier to the later one.

Before the $i$th split, $\rsf_0$ contains the vertices of $\rsf_i,\dots,\rsf_k$.
With $\alpha_i=\alpha_{\rsf_i}$, the term of the descent in the sum of~\eqref{eqS:xi} is therefore
\begin{equation} \label{eq:sector}
    \prod_{i=1}^{k}\frac{-1}{\alpha_i{+}\cdots{+}\alpha_k}{=}(-1)^k\!\!\int_{0\le t_1\le\cdots\le t_k}\!\!\!e^{-\sum_i\alpha_it_i}\,\d^k\vec t\,,
\end{equation}
where the integral is evaluated in the differences of consecutive variables, as in~\eqref{eq:coneIntegral}.

To a reachable face we assign the cone
\begin{equation} \label{eq:coneDef}
    K_\Fm(\f){=}\big\{\vec t\in\mathbb R^{k}_{\ge0}\ :\ t_{\rsf'}\ge t_\rsf\ \text{for all}\ \rsf\to\rsf'\big\}\,,
\end{equation}
with one coordinate $t_\rsf$ for every region in $\Rsf^W_\f$, where $\rsf\to\rsf'$ stands for an oriented edge from $\rsf$ to $\rsf'$.
It generalizes the cone $K_\g$ of~\eqref{eqS:laplace}, which is the case of the cell (see~\eqref{eq:coneCell} below).
A generic point of this cone has its coordinates in one of the orders that belong to a descent, and every such order occurs.
Summing~\eqref{eq:sector} over the descents therefore gives $(-1)^k$ times the integral over the cone $K_\Fm(\f)$.
After accounting for the prefactor of~\eqref{eqS:xi}, the entry is
\begin{equation} \label{eq:xiEntries}
    \xi_\Fm(\f){=}\frac{(-1)^{k}}{|\Csf_\f|}\,I\big(K_\Fm(\f)\big)
\end{equation}
where
\begin{equation} \label{eq:IK}
    I(K){:=}\int_{K}e^{-\sum_{\rsf}\alpha_\rsf t_\rsf}\,\d\vec t
\end{equation}
is the integral over a cone $K$.
If $\f$ is not reachable from $\Fm$, we let $K_\Fm(\f)$ be the empty set, so that $I(\varnothing)=0$ and~\eqref{eq:xiEntries} holds for every extended minor $\Fm$ and every bounded face $\f$.

For example, the single descent of App.~\ref{app:reorganized} from the cell of the two-site chain to the vertex in which the edge points from $1$ to $2$,
\begin{equation} \label{eq:descentTwoSite}
    \exttwoC[.6]{p}{p}{p}{splitColor}{splitColor}{splitColor}
    \underset{\frac{-1}{\alpha_1+\alpha_2}}{\lessdot}
    \exttwoC[.6]{r}{r}{p}{tailColor}{splitColor}{splitColor}
    \underset{\frac{-1}{\alpha_2}}{\lessdot}
    \exttwoC[.6]{r}{r}{r}{black}{tailColor}{splitColor}\,,
\end{equation}
takes out $\{1\}$ and then $\{2\}$, so that $k=2$.
Here, $\rsf_0$ is drawn in \textcolor{splitColor}{violet} and the tail of each split in \textcolor{tailColor}{magenta}.
The term of the descent is the product of the two factors under the splits, and by~\eqref{eq:sector} it is the integral over $0\le t_1\le t_2$.
This is the whole cone, since the edge from $1$ to $2$ requires $t_2\ge t_1$, and the entry is
\begin{equation} \label{eq:entryTwoSite}
    \xi_{\Qm_\varnothing}\big(\exttwo[.5]{r}{r}{r}\big){=}\frac{1}{\alpha_2(\alpha_1{+}\alpha_2)}\,.
\end{equation}
For the face $\exttwo[.6]{p}{r}{r}$, in which both vertices form one region, $k=1$, the cone is the half-line $t\ge0$, and the entry is $-1/(\alpha_1+\alpha_2)$.

We have already encountered two special cases of the cones $K_\Fm(\f)$.
The first is the cell, $\Fm=\Qm_B$.
Its set $W$ contains every vertex, and every bounded face $\g$ with the broken set $B$ is reachable.
Every region of $\g$ is then in $\Rsf^W_\g$, so that the cone~\eqref{eq:coneDef} is the cone $K_\g$ of~\eqref{eqS:laplace},
\begin{equation} \label{eq:coneCell}
    K_{\Qm_B}(\g){=}K_\g\,,
    \qquad
    \xi_{\Qm_B}(\g){=}c^{\rm lead}_\g\,,
\end{equation}
and~\eqref{eq:xiEntries} is the formula~\eqref{eqS:laplace}.
The second is a bounded face $\Fm$.
Its set $W$ is empty, and the only reachable face is $\Fm$ itself.
The cone has no coordinates and is a point,
\begin{equation} \label{eq:conePoint}
    K_\Fm(\Fm){=}\{\mathrm{point}\}\,,
    \qquad
    \xi_\Fm(\Fm){=}\frac{1}{|\Csf_\Fm|}\,.
\end{equation}

\paragraph{The exchange relation.}
The exchange relation~\eqref{eqS:exchange} is an identity between row vectors, which have one entry for every bounded face $\f$.
With the entries of $\mathbf M$ given above~\eqref{eqS:walks}, the $\f$-component becomes
\begin{align} \label{eq:exchangeEntry}
    &\xi_\Fm(\f)\,\Lambda_\f+\sum_{\g\lessdot\f}\xi_\Fm(\g)\,\frac{|\Csf_\g|}{|\Csf_\f|}\,L_{\g\f}
    \nn\\
    &\qquad{=}\Lambda_\Fm\,\xi_\Fm(\f)+\sum_{\Fm\lessdot\Fm'}L_{\Fm\Fm'}\,\xi_{\Fm'}(\f)\,,
\end{align}
where the first sum runs over the \emph{pinches} $\g$ of $\f$, the bounded faces that are obtained from $\f$ by pinching the oriented edges between two of its regions, and the second over the splits of $\Fm$.
A pinch is a reverse split: $\g$ is a pinch of $\f$ exactly if $\f$ is a split of $\g$.
By~\eqref{eqS:xi}, $\xi_\Fm(\g) \propto 1/|\Csf_\g|$ and $\xi_\Fm(\g) |\Csf_\g| / |\Csf_\f| \propto 1/|\Csf_\f|$, so that an overall factor of $1/|\Csf_\f|$ in \eqref{eq:exchangeEntry} can be factored out.

We prove~\eqref{eq:exchangeEntry} in three steps.
First, we show that the regions that $\Fm$ shares with $\f$ give the same terms on both sides.
Second, we use the divergence theorem to turn the integral over a cone into a sum over its facets.
Third, we show that the facets are the cones of the pinches of $\f$ and of the splits of $\Fm$.

\paragraph{The shared regions.}
Let $\f$ be a face that is reachable from $\Fm$.
A descent only divides $\rsf_0(\Fm)$, so that every other region of $\Fm$ is also a region of $\f$: we call these regions \emph{shared}.
A shared region has the same energy in $\f$ as in $\Fm$, and the cone $K_\Fm(\f)$ has one variable for every region of $\f$ inside $W$ and none for the shared regions.
The shared regions appear in~\eqref{eq:exchangeEntry} in the diagonal letters and in the splits.
In the diagonal letters their terms are equal, so that $\Lambda_\f-\Lambda_\Fm$ is the sum of $\alpha_\rsf\slog{E_\rsf}$ over the regions $\rsf$ of $\f$ inside $W$.
A split of a shared region appears once on each side: if $\Fm\lessdot\Fm'$ divides a region that $\Fm$ shares with $\g$, and $\g\lessdot\f$ divides it in the same way, the two splits have the same letter and the same cone, $K_\Fm(\g)=K_{\Fm'}(\f)$.
For example, for the three-site chain,
\begin{equation} \label{eq:commutingSquare}
    \begin{array}{ccc}
        \Fm{=}\extgraphC[.5]{1/0/0/black,2/1.1/0/black,3/2.2/0/splitColor,0/1.1/.8/splitColor}{1/2/p/black,2/3/r/black,1/0/r/black,2/0/r/black,3/0/p/splitColor} & \lessdot & \Fm'{=}\extgraphC[.5]{1/0/0/black,2/1.1/0/black,3/2.2/0/splitColor,0/1.1/.8/splitColor}{1/2/r/black,2/3/r/black,1/0/r/black,2/0/r/black,3/0/p/splitColor}
        \\[2pt]
        \big\downarrow{\scriptstyle\text{descent}} & & \big\downarrow{\scriptstyle\text{descent}}
        \\[2pt]
        \g{=}\extgraphC[.5]{1/0/0/black,2/1.1/0/black,3/2.2/0/black,0/1.1/.8/black}{1/2/p/black,2/3/r/black,1/0/r/black,2/0/r/black,3/0/r/black} & \lessdot & \f{=}\extgraphC[.5]{1/0/0/black,2/1.1/0/black,3/2.2/0/black,0/1.1/.8/black}{1/2/r/black,2/3/r/black,1/0/r/black,2/0/r/black,3/0/r/black}
    \end{array}
\end{equation}
where $\rsf_0$ is drawn in \textcolor{splitColor}{violet}: the horizontal splits divide the region of the vertices $1$ and $2$, and the descents take the vertex $3$ out of $\rsf_0$.
By~\eqref{eq:xiEntries}, the two terms are equal, and we leave them out.
Every other split in~\eqref{eq:exchangeEntry} divides a region inside $W$ or has an empty cone: if $\g$ and $\f$ are both reachable from $\Fm$, the split $\g\lessdot\f$ divides a region in $\Rsf^W_\g$, and if $\f$ is reachable from both $\Fm$ and $\Fm'$, the split $\Fm\lessdot\Fm'$ divides $\rsf_0(\Fm)$.
After removing the shared regions and moving the pinches to the right-hand side, it remains to show that
\begin{align} \label{eq:exchangeReduced}
    &\sum_{\rsf\in\Rsf^W_\f}\!\alpha_\rsf\slog{E_\rsf}\,\xi_\Fm(\f)
    \nn\\
    &\quad{=}-\sum_{\g\lessdot\f}\xi_\Fm(\g)\,\frac{|\Csf_\g|}{|\Csf_\f|}\,L_{\g\f}+\sum_{\Fm\lessdot\Fm'}L_{\Fm\Fm'}\,\xi_{\Fm'}(\f)\,,
\end{align}
where the first sum runs over the pinches of $\f$ that join two regions inside $W$, and the second over the splits of $\Fm$ that divide $\rsf_0(\Fm)$.
By~\eqref{eq:xiEntries}, every entry in~\eqref{eq:exchangeReduced} is an integral over a cone: $I(K_\Fm(\f))$ on the left-hand side, and $I(K_\Fm(\g))$ for a pinch and $I(K_{\Fm'}(\f))$ for a split on the right-hand side.
In the next two steps we show that the cones on the right-hand side are the facets of the cone on the left-hand side.

\paragraph{The divergence theorem.}
Let $K=K_\Fm(\f)$ be non-empty.
Its variables are the $t_\rsf$ with $\rsf\in\Rsf^W_\f$, and it is defined by the inequalities $\ell_i(\vec t)\ge0$ of~\eqref{eq:coneDef}, each of the form $t_\rsf\ge0$ or $t_{\rsf'}-t_\rsf\ge0$.
Let $\Phi_i$ be its facet, the part of its boundary on which $\ell_i=0$.
We write $\vec\alpha\cdot\vec t=\sum_{\rsf\in\Rsf^W_\f}\alpha_\rsf t_\rsf$ for the exponent in~\eqref{eq:IK}.
To relate $I(K)$ to the integrals over the facets, we differentiate the integrand in a fixed direction $\vec\lambda$, which has one component $\lambda_\rsf$ for every region $\rsf\in\Rsf^W_\f$,
\begin{equation} \label{eq:directional}
    \vec\lambda\cdot\partial_{\vec t}\,e^{-\vec\alpha\cdot\vec t}{=}\sum_{\rsf}\lambda_\rsf\frac{\partial}{\partial t_\rsf}\,e^{-\vec\alpha\cdot\vec t}{=}-(\vec\alpha\cdot\vec\lambda)\,e^{-\vec\alpha\cdot\vec t}\,.
\end{equation}
Integrating both sides over $K$, the left-hand side is a total derivative and becomes, by the divergence theorem, a sum of boundary terms, one for each facet:
\begin{equation} \label{eq:divergence}
    (\vec\alpha\cdot\vec\lambda)\,I(K){=}\sum_{i}\ell_i(\vec\lambda)\,I(\Phi_i)\,,
\end{equation}
where $I(\Phi_i)$ is the integral~\eqref{eq:IK} over the facet $\Phi_i$, and $\ell_i(\vec\lambda)$ is $\lambda_\rsf$ for a facet with $t_\rsf=0$, and $\lambda_{\rsf'}-\lambda_\rsf$ for a facet with $t_{\rsf'}=t_\rsf$.
The integrals converge for positive $\alpha_\rsf$, and since they evaluate to rational functions of the $\alpha_\rsf$, the identity continues to all $\alpha_\rsf$.

\paragraph{The facets are the splits.}
The identity~\eqref{eq:divergence} holds for every $\vec\lambda$ that does not depend on the integration variables.
We choose the letters of the energies of the regions in $\Rsf^W_\f$, $\lambda_\rsf=\slog{E_\rsf}$, since the left-hand side of~\eqref{eq:divergence} is then the first term of~\eqref{eq:exchangeReduced}.
The facets of $K_\Fm(\f)$ are the cones of the pairs that are obtained by one pinch of $\f$ or by one split of $\Fm$, and $\ell_i(\vec\lambda)$ is the letter of the corresponding split, up to a sign:
\begin{center}
    \setlength{\tabcolsep}{9pt}
    \begin{tabular}{@{}cccc@{}}
        \toprule
        facet & is the cone & of the split & $\ell_i(\vec\lambda)$ \\
        \midrule
        $t_{\rsf'}=t_\rsf$ & $K_\Fm(\g)$ & $\g\lessdot\f$ & $L_{\g\f}$ \\
        $t_\rsf=0$ & $K_{\Fm'}(\f)$ & $\Fm\lessdot\Fm'$ & $-L_{\Fm\Fm'}$ \\
        \bottomrule
    \end{tabular}
\end{center}
We derive the two lines of the table in turn.

Consider first a facet on which $t_{\rsf'}=t_\rsf$, for two regions with oriented edges from $\rsf$ to $\rsf'$.
On this facet the two regions share one variable, which enters the exponent with $\alpha_\rsf+\alpha_{\rsf'}$.
The facet is therefore the cone $K_\Fm(\g)$ of the pinch $\g$ of $\f$ in which $\rsf$ and $\rsf'$ form one region:
\begin{equation*}
    \underset{K_\Fm(\g):\ t_{\rsf'}=t_\rsf}{\g{=}\regpair{p}{splitColor}{splitColor}{$\rsf$}{$\rsf'$}}
    \ \lessdot\
    \underset{K_\Fm(\f):\ t_{\rsf'}\ge t_\rsf}{\f{=}\regpair{r}{tailColor}{black}{$\rsf$}{$\rsf'$}}
\end{equation*}
Only the two regions are drawn: the grey dashed lines stand for the rest of the minor, and the dots for further edges between the two regions.
As in the descents above, the region that the split divides is drawn in \textcolor{splitColor}{violet} and its tail in \textcolor{tailColor}{magenta}.
For this facet $\ell_i(\vec t)=t_{\rsf'}-t_\rsf$, so that its coefficient in~\eqref{eq:divergence} is $\ell_i(\vec\lambda)=\slog{E_{\rsf'}}-\slog{E_\rsf}=\slog{E_{\rsf'}/E_\rsf}$.
This is the letter $L_{\g\f}$ of the split $\g\lessdot\f$, which has the tail $\rsf$ and the head $\rsf'$.
If a third region lies on a directed path from $\rsf$ to $\rsf'$, the set $t_{\rsf'}=t_\rsf$ is not a facet, since a third variable is forced to the same value, and there is no pinch either, since joining the two regions would give a directed cycle.

Consider next a facet on which $t_\rsf=0$.
On this facet the variable $t_\rsf$ is absent, so that the facet is the cone $K_{\Fm'}(\f)$ of the split $\Fm\lessdot\Fm'$ that divides $\rsf$ off $\rsf_0(\Fm)$:
\begin{equation*}
    \underset{K_\Fm(\f):\ t_\rsf\ge0}{\Fm{=}\regpair{p}{splitColor}{splitColor}{$\rsf$}{$0$}}
    \ \lessdot\
    \underset{K_{\Fm'}(\f):\ t_\rsf=0}{\Fm'{=}\regpair{r}{tailColor}{splitColor}{$\rsf$}{$0$}}
\end{equation*}
Here, the region labelled $0$ is $\rsf_0(\Fm')$, the part of $\rsf_0(\Fm)$ that remains after $\rsf$ is taken out.
For this facet $\ell_i(\vec t)=t_\rsf$, so that its coefficient in~\eqref{eq:divergence} is $\ell_i(\vec\lambda)=\slog{E_\rsf}$.
The split $\Fm\lessdot\Fm'$ has the tail $\rsf$, and its head is the region of $0$, which has the energy one.
Its letter is therefore $L_{\Fm\Fm'}=\slog{1/E_\rsf}=-\slog{E_\rsf}$, and the coefficient is $-L_{\Fm\Fm'}$.
If another region inside $W$ has an oriented edge into $\rsf$, the set $t_\rsf=0$ is not a facet, since the variable of that region is forced to vanish as well, and there is no such split either, since $\rsf$ cannot be divided off first.

\paragraph{The sum over the facets.}
We insert the table into the divergence theorem~\eqref{eq:divergence} for the cone $K_\Fm(\f)$.
By~\eqref{eq:xiEntries}, the integrals are entries of the vectors: $I(K_\Fm(\f))=(-1)^k|\Csf_\f|\,\xi_\Fm(\f)$, while the cones of $\g$ and of $\Fm'$ have one variable less, so that $I(K_\Fm(\g))=(-1)^{k-1}|\Csf_\g|\,\xi_\Fm(\g)$ and $I(K_{\Fm'}(\f))=(-1)^{k-1}|\Csf_\f|\,\xi_{\Fm'}(\f)$.
Dividing by $(-1)^k|\Csf_\f|$ gives~\eqref{eq:exchangeReduced} term by term: the left-hand side of~\eqref{eq:divergence} becomes its left-hand side, the facets with $t_{\rsf'}=t_\rsf$ become the pinches, and the facets with $t_\rsf=0$ become the splits.
If $\f$ is not reachable from $\Fm$, every term of~\eqref{eq:exchangeReduced} vanishes.
This proves~\eqref{eq:exchangeReduced}, and with it~\eqref{eq:exchangeEntry} for every bounded face $\f$ and the exchange relation~\eqref{eqS:exchange}.

\paragraph{An example for the three-site chain.}
Let $\Fm$ be the extended minor~\eqref{eq:compatibleExample} and $\f$ the last face of~\eqref{eq:descentExample}.
The cone $K_\Fm(\f)$ is the set $0\le t_2\le t_3$:
\begin{center}
    \begin{tikzpicture}[scale=1.25]
        \fill[gray!18] (0,0) -- (0,2.3) -- (2.3,2.3) -- cycle;
        \draw[->,gray] (0,0) -- (2.7,0) node[right,black] {$t_2$};
        \draw[->,gray] (0,0) -- (0,2.7) node[above,black] {$t_3$};
        \draw[line width=1pt] (0,2.3) -- (0,0) -- (2.3,2.3);
        \node at (.72,1.75) {$K_\Fm(\f)$};
        \node at (.72,1.35) {$\f{=}$\,\extgraphC[.4]{1/0/0/black,2/1.1/0/black,3/2.2/0/black,0/1.1/.8/black}{1/2/r/black,2/3/r/black,1/0/r/black,2/0/r/black,3/0/r/black}};
        \node[anchor=east,align=center] at (-.15,1.2) {$t_2{=}0$:\ $K_{\Fm'}(\f)$\\[2pt] $\Fm'{=}$\,\extgraphC[.4]{1/0/0/black,2/1.1/0/black,3/2.2/0/splitColor,0/1.1/.8/splitColor}{1/2/r/black,2/3/r/black,1/0/r/black,2/0/r/black,3/0/p/splitColor}};
        \node[anchor=west,align=center] at (1.45,1.0) {$t_3{=}t_2$:\ $K_\Fm(\g)$\\[2pt] $\g{=}$\,\extgraphC[.4]{1/0/0/black,2/1.1/0/black,3/2.2/0/black,0/1.1/.8/black}{1/2/r/black,2/3/p/black,1/0/r/black,2/0/r/black,3/0/r/black}};
        \node[anchor=east] at (-.15,2.25) {$\Fm{=}$\,\extgraphC[.4]{1/0/0/black,2/1.1/0/splitColor,3/2.2/0/splitColor,0/1.1/.8/splitColor}{1/2/r/black,2/3/p/splitColor,1/0/r/black,2/0/p/splitColor,3/0/p/splitColor}};
    \end{tikzpicture}
\end{center}
The facet $t_3=t_2$ is the cone $K_\Fm(\g)$ of the last face $\g$ of~\eqref{eq:descentExampleOne}, in which the vertices $2$ and $3$ form one region, and $\f$ is a split of $\g$.
The facet $t_2=0$ is the cone $K_{\Fm'}(\f)$ of the second minor $\Fm'$ of~\eqref{eq:descentExample}, which is a split of $\Fm$.
The three integrals are those over $0\le t_2\le t_3$, over the single variable of the region of $\g$ that contains the vertices $2$ and $3$, and over $t_3\ge0$.
By~\eqref{eq:xiEntries}, they are $\xi_\Fm(\f)$, $-\xi_\Fm(\g)$ and $-\xi_{\Fm'}(\f)$.
With these entries, the component~\eqref{eq:exchangeEntry} of the exchange relation for the face $\f$ is
\begin{align} \label{eq:divExample}
    &\overbrace{\frac{1}{\alpha_3\alpha_{23}}}^{\xi_\Fm(\f)}\,\overbrace{\big(\alpha_1\slog{E_1}{+}\alpha_2\slog{E_2}{+}\alpha_3\slog{E_3}\big)}^{\Lambda_\f}{+}\overbrace{\frac{-1}{\alpha_{23}}}^{\xi_\Fm(\g)}\,\overbrace{\slog[\Big]{\frac{E_3}{E_2}}}^{L_{\g\f}}
    \nn\\
    &\quad{=}\underbrace{\alpha_1\slog{E_1}}_{\Lambda_\Fm}\,\underbrace{\frac{1}{\alpha_3\alpha_{23}}}_{\xi_\Fm(\f)}+\underbrace{\slog[\Big]{\frac{1}{E_2}}}_{L_{\Fm\Fm'}}\,\underbrace{\frac{-1}{\alpha_3}}_{\xi_{\Fm'}(\f)}\,,
\end{align}
where $\alpha_{23}=\alpha_2+\alpha_3$, and $E_1$, $E_2$ and $E_3$ are the energies of the vertices in $\f$.
The vertex $1$ is a shared region, and its term is the same on both sides.
The remaining terms are the divergence theorem~\eqref{eq:divergence} for the cone $0\le t_2\le t_3$.
Only the entries have poles in the $\alpha_v$; the letters have none.

\paragraph{The end of a walk.}
A walk of~\eqref{eqS:chains} ends with the contraction of the vector of its last minor $\Fm$ with $\mathbf C\cdot\vec b$.
The vector $\vec b$ is $(-1)^{|B|}$ on the vertices of $\Qm_B$ and zero on its other bounded faces.
At a vertex $\vm$ every region has one vertex, so that $C_{\vm\vm}=|\Csf_\vm|$ by~\eqref{eqS:coaction}, which cancels the factor $1/|\Csf_\vm|$ in~\eqref{eq:xiEntries}.
The contraction is therefore a sum of cone integrals,
\begin{equation} \label{eq:contractionSum}
    \vec\xi_\Fm{\cdot}\mathbf C{\cdot}\vec b{=}(-1)^{|B|+|W|}\sum_{\vm}I\big(K_\Fm(\vm)\big)\,,
\end{equation}
over the vertices $\vm$ of $\Qm_B$ that are reachable from $\Fm$.
Such a vertex contains the shared regions of $\Fm$, so that the sum is empty, and the contraction vanishes, unless every shared region is a single vertex.

If every shared region is a single vertex, the vertices in the sum are the acyclic orientations of the edges of $\G\setminus B$ between the vertices of $W$.
Their cones fill the orthant without overlap: a generic point $\vec t$ lies in the cone of the one orientation in which every edge points from the smaller to the larger $t_v$.
The integrals therefore add up to the integral over the orthant,
\begin{equation} \label{eq:orthant}
    \sum_{\vm}I\big(K_\Fm(\vm)\big){=}I\big(\mathbb R^{|W|}_{\ge0}\big){=}\prod_{v\in W}\frac{1}{\alpha_v}\,,
\end{equation}
and the contraction is $(-1)^{|B|+|W|}/\prod_{v\in W}\alpha_v$.
If $\Fm$ is itself a vertex, $W$ is empty and the contraction is the sign $(-1)^{|B|}$.

\paragraph{The walks that survive.}
It remains to show that the walks that do not end on a vertex cancel.
Let $\Fm_m$ be the last minor of a walk, and suppose that it is not a vertex.
If a shared region of $\Fm_m$ has more than one vertex, the contraction vanishes, as shown below~\eqref{eq:contractionSum}, and the walk does not contribute.
If every shared region of $\Fm_m$ is a single vertex, then $W=W_{\Fm_m}$ is not empty, and the contraction is $(-1)^{|B|+|W|}/\prod_{v\in W}\alpha_v$ by~\eqref{eq:orthant}.
In this case we pair the walk with a walk in another cell.

Since $\G$ is connected and has more than one vertex, some edge has an end in $W$; let $e$ be the first such edge in a fixed order of the edges.
Along a walk the sets $W_{\Fm_i}$ only shrink, so that $e$ has an end in $W_{\Fm_i}$ for every minor of the walk.
In every minor of the walk, $e$ is therefore broken, pinched inside the region of $0$, or oriented into the region of $0$.
We change $e$ in every minor of the walk, from broken to unbroken or from unbroken to broken.
The result is again a walk, in the cell $\Qm_{B'}$ whose broken set differs from $B$ by $e$: the region of $0$ stays connected through the vertex $0$, and no other region contains $e$.

The two walks have the same letters, since by~\eqref{eq:regionEquations} a broken edge and an edge oriented out of a region both add $+Y_e$ to its energy.
Their last minors have the same $W$, so that their contractions differ only by the sign $(-1)^{|B|}$, and the two walks cancel.
The edge $e$ is determined by $W$ alone, so that changing it twice gives back the original walk, and the walks are matched in pairs.
For example, consider the walks that divide the vertex $1$ off the region of $0$ in the two-site chain
\begin{center}
    \setlength{\tabcolsep}{5pt}
    \begin{tabular}{@{}cccc@{}}
        \toprule
        $\Qm_B$ & & $\Fm$ & $\vec\xi_\Fm{\cdot}\mathbf C{\cdot}\vec b$ \\
        \midrule
        \rule{0pt}{18pt}$\Qm_\varnothing{=}\exttwo[.6]{p}{p}{p}$ & $\underset{\slog{1/(X_1+Y)}}{\lessdot}$ & $\exttwo[.6]{r}{r}{p}$ & ${-}\dfrac{1}{\alpha_2}$ \\[10pt]
        $\Qm_{\{e\}}{=}\exttwo[.6]{b}{p}{p}$ & $\underset{\slog{1/(X_1+Y)}}{\lessdot}$ & $\exttwo[.6]{b}{r}{p}$ & ${+}\dfrac{1}{\alpha_2}$ \\[8pt]
        \bottomrule
    \end{tabular}
\end{center}
Each row is a walk of one step, from the cell $\Qm_B$ to its last minor $\Fm$, with the letter of the split written under it.
The head of this split is the region of $0$, whose energy is one, and the tail is the vertex $1$~\eqref{eq:stepLetter}.
The edge $e$ between the vertices $1$ and $2$ is oriented in the first row and broken in the second.
The last column is the contraction of the vector of the last minor with $\mathbf C\cdot\vec b$, which is $(-1)^{|B|+1}/\alpha_2$ by~\eqref{eq:orthant} with $W=\{2\}$.
The two walks have the same letter and opposite contractions.

The walks that survive are therefore those that end on a vertex of their cell, each with the sign $(-1)^{|B|}$, which is the replacement~\eqref{eqS:contraction}.
As an independent check, we have compared~\eqref{eq:flagRule} at weights $n$, $n+1$ and $n+2$, word by word, against the sum over walks~\eqref{eqS:walks} at generic exponents, on the chains with two to four sites, the four-site star, the bubble, the triangle, the triangle with a tail, the box and the theta graph.

\appsub{app:functions}{The MPL expansion of the wavefunction coefficient}

With the full coefficients~\eqref{eqS:lattice}, the product~\eqref{eqS:cPb} also determines $\tilde\psi_\G^\frw$ beyond the symbol.
It replaces the physical contour by the cut contours, so that every integral in~\eqref{eqS:cPb} is a period $P_{\g\h}$ over the bounded domain $\Delta_\g$, a product of simplices.
On $\Delta_\g$, the residue of $\vphi_\h$ has logarithmic singularities on the faces of the simplices and on the propagators that cross $\Delta_\g$ (we deform all contours below such poles using $+i0$), and the twist $u_\G$ is a product of powers of the coordinates.
The periods $P_{\g\h}$ are finite by construction. 
Therefore, one can always expand the twist in the $\alpha_v$ inside the integrand. Then every order of $P_{\g\h}$ is an iterated integral of logarithmic forms over a simplex, which, after shuffle regularization at its faces, is a finite combination of MPLs $G(a_1,\dots,a_k;z)$~\cite{Gonch2} with the energies~\eqref{eq:regionEquations} as letters. Furthermore, each MPL in the FRW expansion can be generated from an MPL that appears in the de Sitter expression by adding repeated entries. 

While the periods $P_{\g\h}$ are finite, the contour coefficients~\eqref{eqS:lattice}, capture all possible poles in the $\alpha_v$. 
Therefore, $\tilde\psi_\G^\frw= \vec c \cdot \mathbf{P} \cdot \vec b$ yields, at every order in the de Sitter expansion, coefficients that are finite sums of MPLs. 
Of course, for conformally coupled scalars, MPL identities ensure that all poles in the contour coefficients $c_\g$ cancel in the wavefunction coefficient. 

For example, consider the two-site chain. 
The cut contours that correspond to the three vertices of the two zonotopes fix both integration coordinates, $x_v=-E_{\rsf_v}$, and the period is a product of powers of the energies,
\begin{equation} \label{eqF:twoSiteVertex}
    \int_{\gamma_\vm}u_\G\,\vphi_\G{=}\pm e^{i\pi\alpha_{12}}E_{\rsf_1}^{\alpha_1}E_{\rsf_2}^{\alpha_2}\,,
\end{equation}
with the minus sign for the broken edge.
At the pinched face, the cut $x_1+x_2=-X_1-X_2$ leaves the segment $x_1=-t$ with $0\le t\le X_1+X_2$, on which
\begin{equation} \label{eqF:twoSitePinched}
    \int_{\gamma_{\exttwo[.45]{p}{r}{r}}}\!\!u_\G\,\vphi_\G{=}{-}e^{i\pi\alpha_{12}}\!\!\int_0^{X_1+X_2}\!\!\!\d t\,\frac{2Y\,t^{\alpha_1}(X_1{+}X_2{-}t)^{\alpha_2}}{(X_1{+}Y{-}t)(t{+}Y{-}X_1)}\,,
\end{equation}
where both propagators are passed with $+i0$.
Expanding in $\alpha_1$ and $\alpha_2$, this becomes a combination of $G$ functions of weight $k+1$ at order $\alpha_1^j \alpha_2^{k-j}$ for $0 \leq j \leq k$, which involve the letters $0$, $X_1{+}X_2$, $X_1{+}Y$ and $X_1{-}Y$.
The coefficients start at $-1/\alpha_{12}$, $1/(\alpha_2\alpha_{12})$, $1/(\alpha_1\alpha_{12})$ and $1/(\alpha_1\alpha_2)$, while the poles cancel against the expansions of the periods, and the full contribution at order $\alpha^0$ is
\begin{equation} \label{eqF:twoSiteDS}
    \tilde\psi^\ds_{\tubetwo{}}{=}\sum_{\sigma=\pm}\sigma\Big[\mathrm{Li}_2\Big({-}\frac{X_2{-}\sigma Y}{X_1{+}Y}\Big)+(1{\leftrightarrow}2)\Big]\,.
\end{equation}
The MPL expansions of more complicated graphs can be obtained using the \texttt{Mathematica} notebook in the repository \repolink. 

For minimally coupled massless scalars in de Sitter space, moving the derivatives that relate their internal lines to conformally coupled ones~\cite{Benincasa:2019vqr} onto the twist leaves the same integrand up to a prefactor, with every $\alpha_v$ shifted by an integer, while the external lines act as the operators $(E\,\partial_E-1)$ on their energies. 
For such cases, one cannot apply~\eqref{eq:valencyShift} to translate the shifts in $\alpha_v$ into derivatives, since the shifts \textit{increase} the powers of the twist instead of \textit{decreasing} them. However, since~\eqref{eqS:lattice} depends on the $\alpha_v$ only through $e^{-2\pi i\alpha_v}$, the same coefficients expand these wavefunction coefficients into the same finite integrals, with shifted powers in the twist. In this construction, all the IR divergences in the dimensional regularization scheme are captured in the expansion coefficient, and every integral over the cut contours remains finite.


\bibliographystyle{utphys}
\bibliography{refs}

\end{document}

%% file: macros.tex
\newcommand{\G}{\mathcal G}
\newcommand{\g}{\mathfrak g}
\newcommand{\f}{\mathfrak f}
\newcommand{\h}{\mathfrak h}
\newcommand{\vm}{\mathfrak v}
\newcommand{\V}{\mathcal V}
\newcommand{\Rsf}{\mathsf R}
\newcommand{\Csf}{\mathsf C}
\newcommand{\rsf}{\mathsf r}

\newcommand{\vphi}{\varphi}
\newcommand{\la}{\langle}
\newcommand{\ra}{\rangle}
\newcommand{\Sym}{\mathcal S}
\newcommand{\slog}[2][]{#1\llbracket#2#1\rrbracket}

\definecolor{darkCyan}{rgb}{0.0,0.45,0.5}

\newcommand{\regionpic}[3][.6]{\adjustbox{valign=c}{\begin{tikzpicture}[scale=#1]
  \foreach \st [count=\i from 1] in {#2}{
    \pgfmathtruncatemacro{\j}{\i+1}
    \coordinate (A) at (\i,0); \coordinate (B) at (\j,0);
    \IfSubStr{,#3,}{,\i,}{\IfSubStr{,#3,}{,\j,}{\colorlet{edgecol}{regColor}}{\colorlet{edgecol}{black}}}{\colorlet{edgecol}{black}}
    \IfStrEq{\st}{p}{\draw[thick,double,edgecol] (A) -- (B);}{}
    \IfStrEq{\st}{b}{\draw[thick,dashed] (A) -- (B);}{}
    \IfStrEq{\st}{r}{\draw[thick] (A) -- (B); \draw[thick,-Stealth] (A) -- ($(A)!.62!(B)$);}{}
    \IfStrEq{\st}{l}{\draw[thick] (A) -- (B); \draw[thick,-Stealth] (B) -- ($(A)!.38!(B)$);}{}
  }
  \foreach \st [count=\i from 1] in {#2}{\pgfmathtruncatemacro{\j}{\i+1}
    \IfSubStr{,#3,}{,\i,}{\fill[regColor] (\i,0) circle (3.4pt);}{\fill[black] (\i,0) circle (2.5pt);}
    \IfSubStr{,#3,}{,\j,}{\fill[regColor] (\j,0) circle (3.4pt);}{\fill[black] (\j,0) circle (2.5pt);}}
\end{tikzpicture}}}

\newcommand{\minor}[2]{%
  \node[minimum width=20pt, minimum height=7pt, inner sep=0pt] (#1) at (#1) {};
  \ifnum\pdfstrcmp{#2}{pinched}=0 \draw[thick,double] (#1.west) -- (#1.east);\fi
  \ifnum\pdfstrcmp{#2}{broken}=0 \draw[thick,dashed] (#1.west) -- (#1.east);\fi
  \ifnum\pdfstrcmp{#2}{right}=0 \draw[thick] (#1.west) -- (#1.east); \draw[thick,-Stealth] (#1.west) -- ($(#1.west)!.62!(#1.east)$);\fi
  \ifnum\pdfstrcmp{#2}{left}=0 \draw[thick] (#1.west) -- (#1.east); \draw[thick,-Stealth] (#1.east) -- ($(#1.west)!.38!(#1.east)$);\fi
  \fill[black] (#1.west) circle (1.6pt); \fill[black] (#1.east) circle (1.6pt);}

\usetikzlibrary{decorations.markings}
\tikzset{
  pinched/.style={thick,double,double distance=1pt},
  broken/.style={thick,dash pattern=on 2.2pt off 1.6pt},
  oriented/.style={thick,decoration={markings,mark=at position .6 with {\arrow{Stealth[length=4.5pt]}}},postaction={decorate}},
  antioriented/.style={thick,decoration={markings,mark=at position .4 with {\arrowreversed{Stealth[length=4.5pt]}}},postaction={decorate}},
}
\newcommand{\decedge}[5]{
  \IfStrEq{#5}{1}{\colorlet{decCol}{regColor}}{\colorlet{decCol}{black}}%
  \IfStrEq{#1}{p}{\draw[pinched,draw=decCol] (#2) to[#4] (#3);}{}%
  \IfStrEq{#1}{b}{\draw[broken] (#2) to[#4] (#3);}{}%
  \IfStrEq{#1}{r}{\draw[oriented] (#2) to[#4] (#3);}{}%
  \IfStrEq{#1}{l}{\draw[antioriented] (#2) to[#4] (#3);}{}}
\newcommand{\decgraph}[4][.6]{\adjustbox{valign=c}{\begin{tikzpicture}[scale=#1]
  \foreach \v/\x/\y in {#2}{\coordinate (v\v) at (\x,\y);}
  \foreach \a/\b/\st/\bend in {#3}{%
    \def\regedge{0}%
    \IfSubStr{,#4,}{,\a,}{\IfSubStr{,#4,}{,\b,}{\def\regedge{1}}{}}{}%
    \decedge{\st}{v\a}{v\b}{bend left=\bend}{\regedge}}
  \foreach \v/\x/\y in {#2}{\IfSubStr{,#4,}{,\v,}{\fill[regColor] (v\v) circle (3.4pt);}{\fill[black] (v\v) circle (2.5pt);}}
\end{tikzpicture}}}

\colorlet{tubeColor}{blue!65!black}
\newcommand{\tubedgraph}[5][.6]{\adjustbox{valign=c}{\begin{tikzpicture}[scale=#1]
  \foreach \v/\x/\y in {#2}{\coordinate (v\v) at (\x,\y);}
  \foreach \tube in {#5}{%
    \gdef\tminx{1000}\gdef\tmaxx{-1000}\gdef\tminy{1000}\gdef\tmaxy{-1000}\gdef\tsize{0}%
    \foreach \t in \tube{%
      \path (v\t); \pgfgetlastxy{\px}{\py}%
      \pgfmathsetmacro{\a}{min(\tminx,\px/1cm*#1/#1)}\xdef\tminx{\a}%
      \pgfmathsetmacro{\a}{max(\tmaxx,\px/1cm*#1/#1)}\xdef\tmaxx{\a}%
      \pgfmathsetmacro{\a}{min(\tminy,\py/1cm*#1/#1)}\xdef\tminy{\a}%
      \pgfmathsetmacro{\a}{max(\tmaxy,\py/1cm*#1/#1)}\xdef\tmaxy{\a}%
      \pgfmathtruncatemacro{\a}{\tsize+1}\xdef\tsize{\a}}%
    \pgfmathsetmacro{\pad}{.26+.13*(\tsize-1)}%
    \draw[tubeColor,semithick,rounded corners=\pad*0.95 cm*#1]
      ($(\tminx cm/#1,\tminy cm/#1)+(-\pad,-\pad)$) rectangle ($(\tmaxx cm/#1,\tmaxy cm/#1)+(\pad,\pad)$);}
  \foreach \a/\b/\st/\bend in {#3}{%
    \def\regedge{0}%
    \IfSubStr{,#4,}{,\a,}{\IfSubStr{,#4,}{,\b,}{\def\regedge{1}}{}}{}%
    \decedge{\st}{v\a}{v\b}{bend left=\bend}{\regedge}}
  \foreach \v/\x/\y in {#2}{\IfSubStr{,#4,}{,\v,}{\fill[regColor] (v\v) circle (3.4pt);}{\fill[black] (v\v) circle (2.5pt);}}
\end{tikzpicture}}}

%% file: fig_flags_prl_col.tex
\newsavebox{\xfQ}\newsavebox{\xfRa}\newsavebox{\xfRb}\newsavebox{\xfP}\newsavebox{\xfR}\newsavebox{\xfL}
\newsavebox{\xfQb}\newsavebox{\xfRab}\newsavebox{\xfRbb}\newsavebox{\xfB}
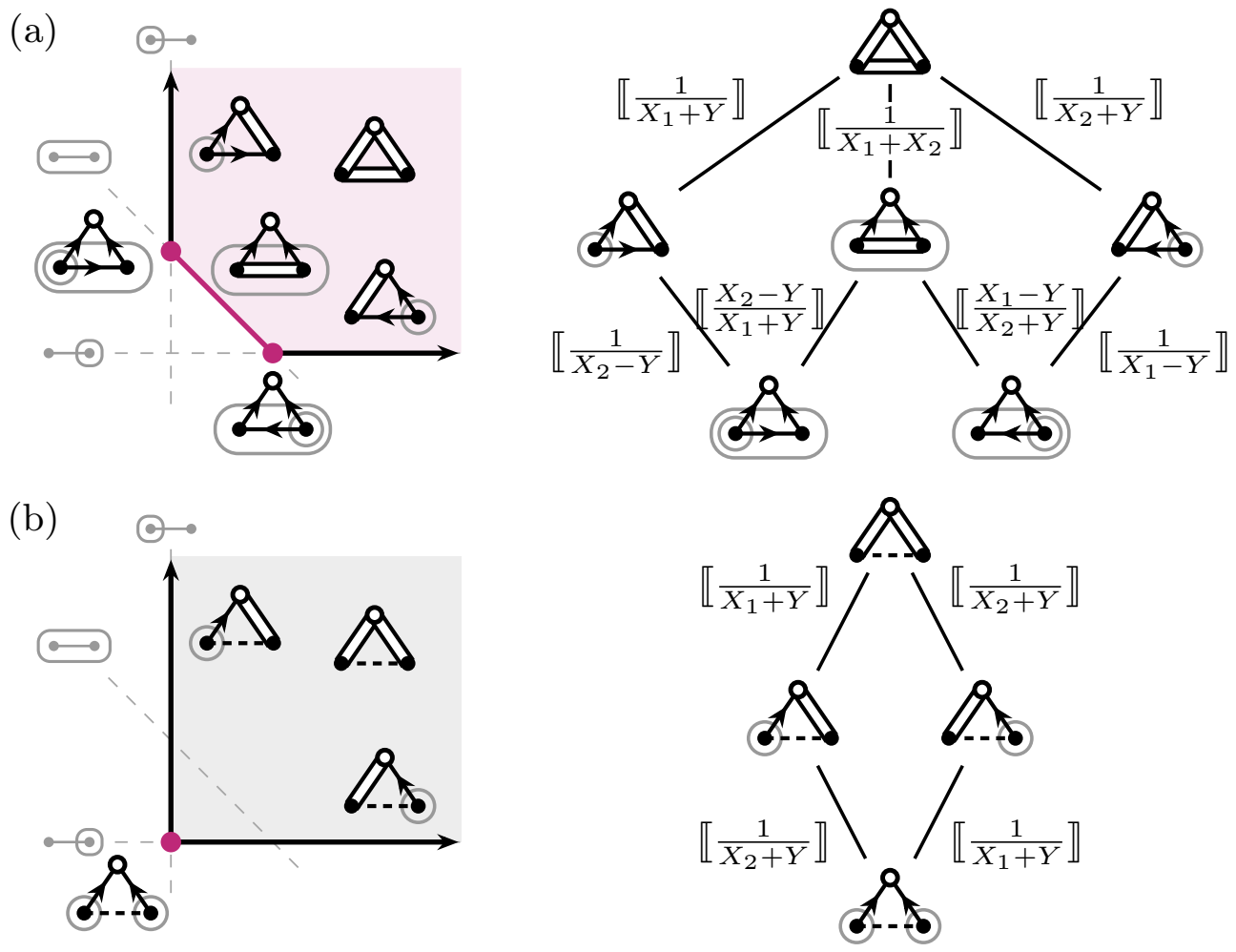
\begin{figure}[t]
\centering
\tikzset{figminor/.style={
    pinched/.style={line width=.95pt,double,double distance=1.9pt},
    broken/.style={line width=.95pt,dash pattern=on 2.1pt off 1.6pt},
    oriented/.style={line width=.95pt,decoration={markings,mark=at position .66 with {\arrow{Stealth[length=4.8pt,width=4.1pt]}}},postaction={decorate}},
    antioriented/.style={line width=.95pt,decoration={markings,mark=at position .34 with {\arrowreversed{Stealth[length=4.8pt,width=4.1pt]}}},postaction={decorate}}}}
\renewcommand{\figvertex}{3.5pt}
\sbox{\xfQ}{\exttwo[.5]{p}{p}{p}}
\sbox{\xfRa}{\exttwo[.5]{r}{r}{p}}
\sbox{\xfRb}{\exttwo[.5]{l}{p}{r}}
\sbox{\xfP}{\exttwo[.5]{p}{r}{r}}
\sbox{\xfR}{\exttwo[.5]{r}{r}{r}}
\sbox{\xfL}{\exttwo[.5]{l}{r}{r}}
\sbox{\xfQb}{\exttwo[.5]{b}{p}{p}}
\sbox{\xfRab}{\exttwo[.5]{b}{r}{p}}%
\sbox{\xfRbb}{\exttwo[.5]{b}{p}{r}}%
\sbox{\xfB}{\exttwo[.5]{b}{r}{r}}%
\resizebox{\columnwidth}{!}{
\begin{tikzpicture}[x=1cm,y=1cm,font=\small,
  plane/.style={x=.42cm,y=.42cm},
  tubegraph/.pic={
    \begin{scope}[x=1cm,y=1cm,scale=.8]
      \IfStrEq{#1}{1}{\path[flagtube,rounded corners=2.4pt] (-.34,-.13) rectangle (-.08,.13);}{}
      \IfStrEq{#1}{2}{\path[flagtube,rounded corners=2.4pt] (.08,-.13) rectangle (.34,.13);}{}
      \IfStrEq{#1}{12}{\path[flagtube,rounded corners=2.8pt] (-.37,-.16) rectangle (.37,.16);}{}
      \draw[semithick,flaggraph] (-.21,0) -- (.21,0);
      \fill[flaggraph] (-.21,0) circle (1.5pt); \fill[flaggraph] (.21,0) circle (1.5pt);
    \end{scope}},
  hyperplanes/.pic={
    \draw[gray!70,dashed,thin] (-1,-2.0) -- (-1,4.75);
    \draw[gray!70,dashed,thin] (-2.1,-1) -- (4.9,-1);
    \draw[gray!70,dashed,thin] (1.5,-1.5) -- (-2.3,2.3);
    \pic at (-1,5.15) {tubegraph=1};
    \pic at (-3.0,-1) {tubegraph=2};
    \pic at (-2.9,2.85) {tubegraph=12};},
  letter/.style={font=\footnotesize,inner sep=1.5pt},
  face/.style={inner sep=2pt}]
  \begin{scope}[plane,shift={(3.9,0)}]
    \fill[regColor!10] (-1,1) -- (-1,4.6) -- (4.7,4.6) -- (4.7,-1) -- (1,-1) -- cycle;
    \pic {hyperplanes};
    \draw[very thick,-{Stealth[length=5pt]}] (-1,1) -- (-1,4.55);
    \draw[very thick,-{Stealth[length=5pt]}] (1,-1) -- (4.65,-1);
    \draw[very thick,regColor] (-1,1) -- (1,-1);
    \fill[regColor] (-1,1) circle (2.4pt); \node[left,inner sep=4pt] at (-1,1) {\usebox{\xfR}};
    \fill[regColor] (1,-1) circle (2.4pt); \node[below,inner sep=4pt] at (1,-1) {\usebox{\xfL}};
    \node at (.95,.95) {\usebox{\xfP}};
    \node[right,inner sep=4pt] at (-1,3.3) {\usebox{\xfRa}};
    \node[above,inner sep=4pt] at (3.3,-1) {\usebox{\xfRb}};
    \node at (3.0,3.0) {\usebox{\xfQ}};
    \node at (-3.7,5.3) {(a)};
  \end{scope}
  \begin{scope}[shift={(7.15,.6)}]
    \node[face] (Q) at (0,1.55) {\usebox{\xfQ}};
    \node[face] (r1) at (-2.2,0) {\usebox{\xfRa}}; \node[face] (p) at (0,0) {\usebox{\xfP}}; \node[face] (r2) at (2.2,0) {\usebox{\xfRb}};
    \node[face] (r) at (-1.0,-1.55) {\usebox{\xfR}}; \node[face] (l) at (1.0,-1.55) {\usebox{\xfL}};
    \begin{scope}[thick]
      \draw (Q) -- node[letter,above left] {$\slog[\big]{\tfrac{1}{X_1+Y}}$} (r1);
      \draw (Q) -- node[letter,fill=white,inner sep=1pt] {$\slog[\big]{\tfrac{1}{X_1+X_2}}$} (p);
      \draw (Q) -- node[letter,above right] {$\slog[\big]{\tfrac{1}{X_2+Y}}$} (r2);
      \draw (r1) -- node[letter,below left,pos=.5] {$\slog[\big]{\tfrac{1}{X_2-Y}}$} (r);
      \draw (r2) -- node[letter,below right,pos=.5] {$\slog[\big]{\tfrac{1}{X_1-Y}}$} (l);
      \draw (p) -- node[letter,left,pos=.34,inner sep=1.5pt] {$\slog[\big]{\tfrac{X_2-Y}{X_1+Y}}$} (r);
      \draw (p) -- node[letter,right,pos=.34,inner sep=1.5pt] {$\slog[\big]{\tfrac{X_1-Y}{X_2+Y}}$} (l);
    \end{scope}
  \end{scope}
  \begin{scope}[plane,shift={(3.9,-9.6)}]
    \fill[gray!14] (-1,-1) -- (-1,4.6) -- (4.7,4.6) -- (4.7,-1) -- cycle;
    \pic {hyperplanes};
    \draw[very thick,-{Stealth[length=5pt]}] (-1,-1) -- (-1,4.55);
    \draw[very thick,-{Stealth[length=5pt]}] (-1,-1) -- (4.65,-1);
    \fill[regColor] (-1,-1) circle (2.4pt); \node at (-2.05,-2.0) {\usebox{\xfB}};
    \node[right,inner sep=4pt] at (-1,3.3) {\usebox{\xfRab}};
    \node[above,inner sep=4pt] at (3.3,-1) {\usebox{\xfRbb}};
    \node at (3.0,3.0) {\usebox{\xfQb}};
    \node at (-3.7,5.3) {(b)};
  \end{scope}
  \begin{scope}[shift={(7.15,-3.43)}]
    \node[face] (Qb) at (0,1.55) {\usebox{\xfQb}};
    \node[face] (s1) at (-.8,0) {\usebox{\xfRab}}; \node[face] (s2) at (.8,0) {\usebox{\xfRbb}};
    \node[face] (b) at (0,-1.55) {\usebox{\xfB}};
    \begin{scope}[thick]
      \draw (Qb) -- node[letter,above left] {$\slog[\big]{\tfrac{1}{X_1+Y}}$} (s1);
      \draw (Qb) -- node[letter,above right] {$\slog[\big]{\tfrac{1}{X_2+Y}}$} (s2);
      \draw (s1) -- node[letter,below left] {$\slog[\big]{\tfrac{1}{X_2+Y}}$} (b);
      \draw (s2) -- node[letter,below right] {$\slog[\big]{\tfrac{1}{X_1+Y}}$} (b);
    \end{scope}
  \end{scope}
\end{tikzpicture}}
\caption{The positive cells associated with the (extended) two-site chain.
(a) The cell $\Qm_\varnothing$ (left) and its faces, ordered by inclusion (right).
Each grey dashed line represents the locus where a propagator vanishes.
Each face is labelled by its extended minor, with vertex $0$ represented by an open circle; the corresponding cut tubing is shown in grey.
A flag is a path from the cell to a vertex, each split localizing to an additional grey line.
(b) The same for $\Qm_{\{e\}}$, whose boundary omits the diagonal line, since its tube contains the broken edge.}
\label{fig:flags2}
\end{figure}

%% file: fig_triangle_cell.tex
\tikzset{triminor/.style={
    pinched/.style={line width=0.80pt,double,double distance=1.37pt},
    oriented/.style={line width=0.80pt,decoration={markings,mark=at position .66 with {\arrow{Stealth[length=3.6pt,width=3.1pt]}}},postaction={decorate}},
    antioriented/.style={line width=0.80pt,decoration={markings,mark=at position .34 with {\arrowreversed{Stealth[length=3.6pt,width=3.1pt]}}},postaction={decorate}}}}
\newcommand{\trihat}[7][0.50]{\adjustbox{valign=c}{\begin{tikzpicture}[x=1cm,y=1cm,scale=#1,triminor]
  \coordinate (v1) at (-.8,-.462); \coordinate (v2) at (.8,-.462); \coordinate (v3) at (0,.924); \coordinate (v0) at (0,0);
  \path[use as bounding box] (-1.05,-1.05) rectangle (1.05,1.05);
  \decedge{#2}{v1}{v2}{bend left=0}{0}\decedge{#3}{v2}{v3}{bend left=0}{0}\decedge{#4}{v1}{v3}{bend left=0}{0}
  \decedge{#5}{v1}{v0}{bend left=0}{0}\decedge{#6}{v2}{v0}{bend left=0}{0}\decedge{#7}{v3}{v0}{bend left=0}{0}
  \filldraw[fill=white,draw=black,line width=0.80pt] (v0) circle (2.02pt);
  \foreach \v in {1,2,3}{\fill[black] (v\v) circle (2.02pt);}
\end{tikzpicture}}}
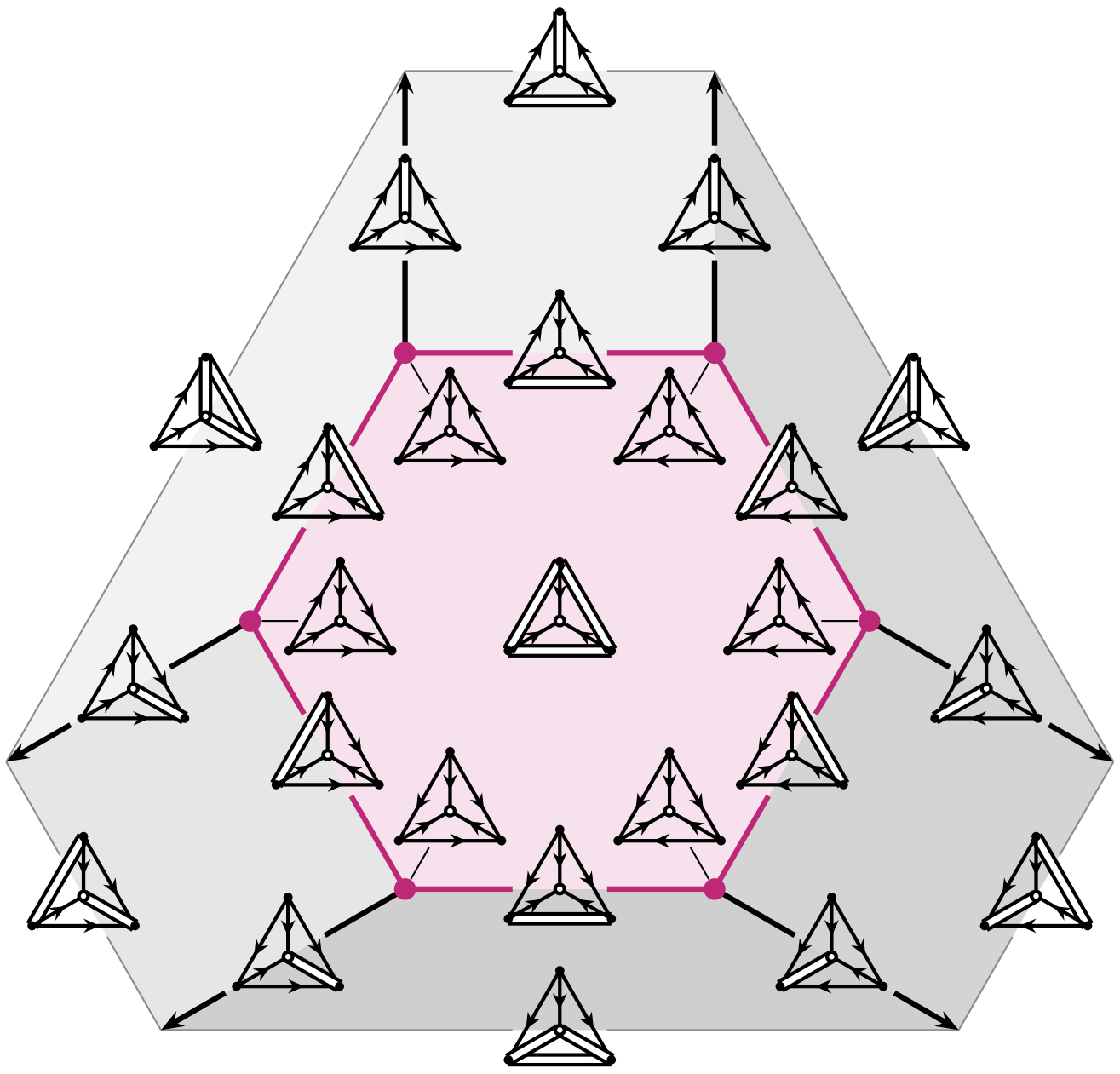
\begin{figure}[t]
\centering
\begin{tikzpicture}[x=1cm,y=1cm,
    facelab/.style={inner sep=1pt},
    cutline/.style={black!45,line width=.4pt},
    leader/.style={black,line width=.4pt}]
  \fill[black!5] (-4.300,-1.094) -- (-2.404,0.000) -- (-1.202,2.082) -- (-1.202,4.271) -- cycle;
  \fill[black!15] (4.300,-1.094) -- (2.404,-0.000) -- (1.202,2.082) -- (1.202,4.271) -- cycle;
  \fill[black!19] (3.098,-3.177) -- (1.202,-2.082) -- (-1.202,-2.082) -- (-3.098,-3.177) -- cycle;
  \fill[black!17] (2.404,-0.000) -- (1.202,-2.082) -- (3.098,-3.177) -- (4.300,-1.094) -- cycle;
  \fill[black!10] (-2.404,0.000) -- (-1.202,-2.082) -- (-3.098,-3.177) -- (-4.300,-1.094) -- cycle;
  \fill[black!6] (-1.202,2.082) -- (1.202,2.082) -- (1.202,4.271) -- (-1.202,4.271) -- cycle;
  \fill[regColor!14] (-1.202,-2.082) -- (1.202,-2.082) -- (2.404,-0.000) -- (1.202,2.082) -- (-1.202,2.082) -- (-2.404,0.000) -- cycle;
  \draw[cutline] (-4.300,-1.094) -- (-2.934,1.271);
  \draw[cutline] (-2.568,1.906) -- (-1.202,4.271);
  \draw[cutline] (4.300,-1.094) -- (2.934,1.271);
  \draw[cutline] (2.568,1.906) -- (1.202,4.271);
  \draw[cutline] (3.098,-3.177) -- (0.367,-3.177);
  \draw[cutline] (-0.367,-3.177) -- (-3.098,-3.177);
  \draw[cutline] (3.098,-3.177) -- (3.515,-2.453);
  \draw[cutline] (3.882,-1.818) -- (4.300,-1.094);
  \draw[cutline] (-3.098,-3.177) -- (-3.515,-2.453);
  \draw[cutline] (-3.882,-1.818) -- (-4.300,-1.094);
  \draw[cutline] (1.202,4.271) -- (0.367,4.271);
  \draw[cutline] (-0.367,4.271) -- (-1.202,4.271);
  \draw[very thick,regColor] (-1.202,-2.082) -- (-0.367,-2.082);
  \draw[very thick,regColor] (0.367,-2.082) -- (1.202,-2.082);
  \draw[very thick,regColor] (1.202,-2.082) -- (1.620,-1.359);
  \draw[very thick,regColor] (1.986,-0.723) -- (2.404,-0.000);
  \draw[very thick,regColor] (2.404,-0.000) -- (1.986,0.723);
  \draw[very thick,regColor] (1.620,1.359) -- (1.202,2.082);
  \draw[very thick,regColor] (1.202,2.082) -- (0.367,2.082);
  \draw[very thick,regColor] (-0.367,2.082) -- (-1.202,2.082);
  \draw[very thick,regColor] (-1.202,2.082) -- (-1.620,1.359);
  \draw[very thick,regColor] (-1.986,0.723) -- (-2.404,0.000);
  \draw[very thick,regColor] (-2.404,0.000) -- (-1.986,-0.723);
  \draw[very thick,regColor] (-1.620,-1.359) -- (-1.202,-2.082);
  \draw[very thick] (-1.202,2.082) -- (-1.202,2.801);
  \draw[very thick,-{Stealth[length=5pt]}] (-1.202,3.694) -- (-1.202,4.271);
  \draw[very thick] (-2.404,0.000) -- (-3.027,-0.360);
  \draw[very thick,-{Stealth[length=5pt]}] (-3.800,-0.806) -- (-4.300,-1.094);
  \draw[very thick] (1.202,2.082) -- (1.202,2.801);
  \draw[very thick,-{Stealth[length=5pt]}] (1.202,3.694) -- (1.202,4.271);
  \draw[very thick] (-1.202,-2.082) -- (-1.825,-2.442);
  \draw[very thick,-{Stealth[length=5pt]}] (-2.598,-2.888) -- (-3.098,-3.177);
  \draw[very thick] (2.404,-0.000) -- (3.027,-0.360);
  \draw[very thick,-{Stealth[length=5pt]}] (3.800,-0.806) -- (4.300,-1.094);
  \draw[very thick] (1.202,-2.082) -- (1.825,-2.442);
  \draw[very thick,-{Stealth[length=5pt]}] (2.598,-2.888) -- (3.098,-3.177);
  \fill[regColor] (-1.202,2.082) circle (2.4pt);
  \fill[regColor] (-2.404,0.000) circle (2.4pt);
  \fill[regColor] (1.202,2.082) circle (2.4pt);
  \fill[regColor] (-1.202,-2.082) circle (2.4pt);
  \fill[regColor] (2.404,-0.000) circle (2.4pt);
  \fill[regColor] (1.202,-2.082) circle (2.4pt);
  \node[facelab] at (0,0) {\trihat{p}{p}{p}{r}{r}{r}};
  \node[facelab] at (-0.000,-2.082) {\trihat{p}{l}{l}{r}{r}{r}};
  \node[facelab] at (1.803,-1.041) {\trihat{l}{p}{l}{r}{r}{r}};
  \node[facelab] at (1.803,1.041) {\trihat{l}{r}{p}{r}{r}{r}};
  \node[facelab] at (0.000,2.082) {\trihat{p}{r}{r}{r}{r}{r}};
  \node[facelab] at (-1.803,1.041) {\trihat{r}{p}{r}{r}{r}{r}};
  \node[facelab] at (-1.803,-1.041) {\trihat{r}{l}{p}{r}{r}{r}};
  \node[facelab] at (-1.202,3.132) {\trihat{r}{r}{r}{r}{r}{p}};
  \draw[leader] (-1.157,2.004) -- (-1.015,1.759);
  \node[facelab] at (-0.852,1.476) {\trihat{r}{r}{r}{r}{r}{r}};
  \node[facelab] at (-3.313,-0.525) {\trihat{r}{l}{r}{r}{p}{r}};
  \draw[leader] (-2.314,0.000) -- (-2.031,0.000);
  \node[facelab] at (-1.704,0.000) {\trihat{r}{l}{r}{r}{r}{r}};
  \node[facelab] at (1.202,3.132) {\trihat{l}{r}{r}{r}{r}{p}};
  \draw[leader] (1.157,2.004) -- (1.015,1.759);
  \node[facelab] at (0.852,1.476) {\trihat{l}{r}{r}{r}{r}{r}};
  \node[facelab] at (-2.111,-2.607) {\trihat{r}{l}{l}{r}{p}{r}};
  \draw[leader] (-1.157,-2.004) -- (-1.015,-1.759);
  \node[facelab] at (-0.852,-1.476) {\trihat{r}{l}{l}{r}{r}{r}};
  \node[facelab] at (3.313,-0.525) {\trihat{l}{r}{l}{p}{r}{r}};
  \draw[leader] (2.314,-0.000) -- (2.031,-0.000);
  \node[facelab] at (1.704,-0.000) {\trihat{l}{r}{l}{r}{r}{r}};
  \node[facelab] at (2.111,-2.607) {\trihat{l}{l}{l}{p}{r}{r}};
  \draw[leader] (1.157,-2.004) -- (1.015,-1.759);
  \node[facelab] at (0.852,-1.476) {\trihat{l}{l}{l}{r}{r}{r}};
  \node[facelab] at (-2.751,1.588) {\trihat{r}{p}{r}{r}{p}{p}};
  \node[facelab] at (2.751,1.588) {\trihat{l}{r}{p}{p}{r}{p}};
  \node[facelab] at (0.000,-3.177) {\trihat{p}{l}{l}{p}{p}{r}};
  \node[facelab] at (3.699,-2.136) {\trihat{l}{p}{l}{p}{r}{r}};
  \node[facelab] at (-3.699,-2.136) {\trihat{r}{l}{p}{r}{p}{r}};
  \node[facelab] at (0.000,4.271) {\trihat{p}{r}{r}{r}{r}{p}};
\end{tikzpicture}
\caption{The positive cell $\mathfrak{Q}_\varnothing$ of the triangle, seen from outside.
Each facet, edge, and vertex is labelled by its extended minor.
The shaded hexagon is the bounded facet, while the surrounding facets continue along the arrows.}
\label{fig:triangleCell}
\end{figure}